\documentclass[letterpaper,twocolumn,10pt]{article}
\pdftrailerid{}
\PassOptionsToPackage{table,dvipsnames}{xcolor}
\usepackage{usenix2019_v3}
\usepackage{xcolor}
\usepackage{graphicx}
\usepackage{tikz}
\usetikzlibrary{arrows.meta}
\usepackage{booktabs}
\usepackage{tabularx}
\usepackage{array}
\usepackage{multirow}
\usepackage{amsmath}
\usepackage{amssymb}
\usepackage{caption}
\usepackage{enumitem}
\setlist{topsep=1pt, itemsep=1pt, parsep=0pt, leftmargin=1.1em}
\usepackage[compact]{titlesec}
\titlespacing*{\paragraph}{0pt}{2pt}{6pt}
\makeatletter
\renewcommand{\sectionautorefname}{\S\@gobble}
\renewcommand{\subsectionautorefname}{\S\@gobble}
\renewcommand{\subsubsectionautorefname}{\S\@gobble}
\makeatother

\hypersetup{
  colorlinks=true,
  linkcolor=blue!90!red,
  citecolor={red!60!black},
  urlcolor={blue!60!black}
}

\usepackage{xspace}
\usepackage{pifont}
\newif\ifosdiloose
\newdimen\osdisavedemergencystretch
\newcommand{\osdilooseemergencystretch}{20pt}
\makeatletter
\osdiloosetrue
\AddToHook{para/end}{%
  \osdisavedemergencystretch=\emergencystretch
  \ifosdiloose\ifx\@captype\@undefined\ifdim\hsize=\columnwidth
    \looseness=-1
    \emergencystretch=\osdilooseemergencystretch\relax
  \fi\fi\fi}
\AddToHook{para/after}{\emergencystretch=\osdisavedemergencystretch}
\makeatother

\makeatletter
\g@addto@macro{\UrlBreaks}{\do\/\do\-\do\.\do\_}
\makeatother

\makeatletter
\def\@maketitle{\newpage
 \null
 \vskip 0.5em
 \begin{center}%
  {\Large\bf \@title \par}%
  \vskip 1.2em
  {\large\it
   \lineskip .5em
   \begin{tabular}[t]{c}\@author
   \end{tabular}\par}%
 \end{center}%
 \par
 \vskip 1.2em
}
\makeatother

\newcommand{\sys}{\textsc{VessaCC}\xspace}
\newcommand{\ir}{\textsc{VESSA}\xspace}
\definecolor{starBlue}{HTML}{315E8B}
\definecolor{starPaleBlue}{HTML}{DEEBF6}
\definecolor{starGold}{HTML}{835600}
\definecolor{starPaleGold}{HTML}{FAE6B4}
\definecolor{starGreen}{HTML}{496546}
\definecolor{starPaleGreen}{HTML}{DFECD8}
\tikzset{
  star diagram/.style={x=1bp,y=-1bp,inner sep=0pt,outer sep=0pt,
    font=\sffamily\fontsize{8.5}{10}\selectfont},
  star box/.style={draw=black!75,fill=white,line width=.55bp,
    rounded corners=.9bp,align=center,inner xsep=3.5bp,inner ysep=3bp},
  star ir/.style={star box,draw=starBlue,fill=starPaleBlue},
  star pass/.style={star box,draw=starGold,fill=starPaleGold},
  star backend/.style={star box,draw=starGreen,fill=starPaleGreen},
  star flow/.style={draw=black!85,line width=.65bp,
    -{Stealth[length=3.6bp,width=3.1bp]}},
  star rule/.style={draw=black!42,line width=.45bp},
  star code/.style={anchor=west,font=\ttfamily\fontsize{8.5}{10}\selectfont},
  star head/.style={anchor=west,font=\sffamily\bfseries\fontsize{8.5}{10}\selectfont},
  star note/.style={font=\rmfamily\itshape\fontsize{8.5}{10}\selectfont}
}

\begin{document}
%-------------------------------------------------------------------------------

% Don't want date printed
\date{}

% Make title bold and 14 pt font (LaTeX default is non-bold, 16 pt)
\title{\Large \bf No Compromise: Performance and Verification in a Certified C
  Compiler through Typed SSA Refinement}

\author{
\begin{tabular}{c@{\hspace{3em}}c}
  \begin{tabular}[b]{c}
    {\rm Feiyang Chen}\\
    {\normalsize Shanghai Jiao Tong University}\\
    {\small\rm\texttt{chenfeiyang04@sjtu.edu.cn}}
  \end{tabular}
  &
  \begin{tabular}[b]{c}
    {\rm Cong Wang}\\
    {\normalsize Tsinghua University}\\
    {\small\rm\texttt{wcon006@gmail.com}}
  \end{tabular}
  \\[1.0em]
  \begin{tabular}[t]{c}
    {\rm Fan Long}\\
    {\normalsize University of Toronto}\\
    {\small\rm\texttt{fanl@cs.toronto.edu}}
  \end{tabular}
  &
  \begin{tabular}[t]{c}
    {\rm Haibo Chen}\\
    {\normalsize Shanghai Jiao Tong University}\\
    {\small\rm\texttt{haibochen@sjtu.edu.cn}}
  \end{tabular}
\end{tabular}
}

\maketitle

%-------------------------------------------------------------------------------
\begin{abstract}
%-------------------------------------------------------------------------------
Certified compilers have long traded performance for soundness, lagging behind
mainstream unverified optimizers such as Clang/LLVM.
As agentic coding and theorem-proving workflows lower verification costs, we
revisit whether this gap is inherent to formal verification or a byproduct of
engineering effort and compiler architecture.

We present \sys, a certified C compiler built on a Lean port of CompCert~3.17
around \ir (\emph{Verified Explicit SSA}), a typed SSA
intermediate representation replacing CompCert's \texttt{CminorSel} and
\texttt{RTLgen} stages and lowering directly to physical RTL.
Developed through \emph{agentic corpus-guided IR design} across 13
specification revisions, \ir balances near one-to-one structural alignment with
LLVM IR against CompCert semantic and backend compatibility.
This alignment enables an \emph{agentic delta refinement} framework that
mass-migrates and proves LLVM O1 optimization passes by iteratively enhancing
strawman passes from side-by-side IR divergences.
\sys delivers machine-checked backward simulations from decoded CompCert C to
assembly.
Across 209 CompCert and LLVM C workloads on
x86-64, \sys \texttt{-O1} achieves
a $1.58\times$ geometric-mean speedup and
$2.06\times$ P90 speedup over CompCert~3.17
($1.105\times$ Clang~20.1.0 \texttt{-O1} runtime).
When holding the backend fixed, \sys \texttt{-O1} achieves $0.989\times$
imported LLVM~O1 IR, demonstrating near parity with LLVM~O1's middle-end
optimizations.
\end{abstract}

%-------------------------------------------------------------------------------
\section{Introduction}
\label{sec:intro}
%-------------------------------------------------------------------------------

\begin{figure*}[t]
\centering
\vspace{-2pt}
\begin{tikzpicture}
  \node[anchor=south west,inner sep=0] (arch) at (0,0)
    {\includegraphics[width=0.88\textwidth]{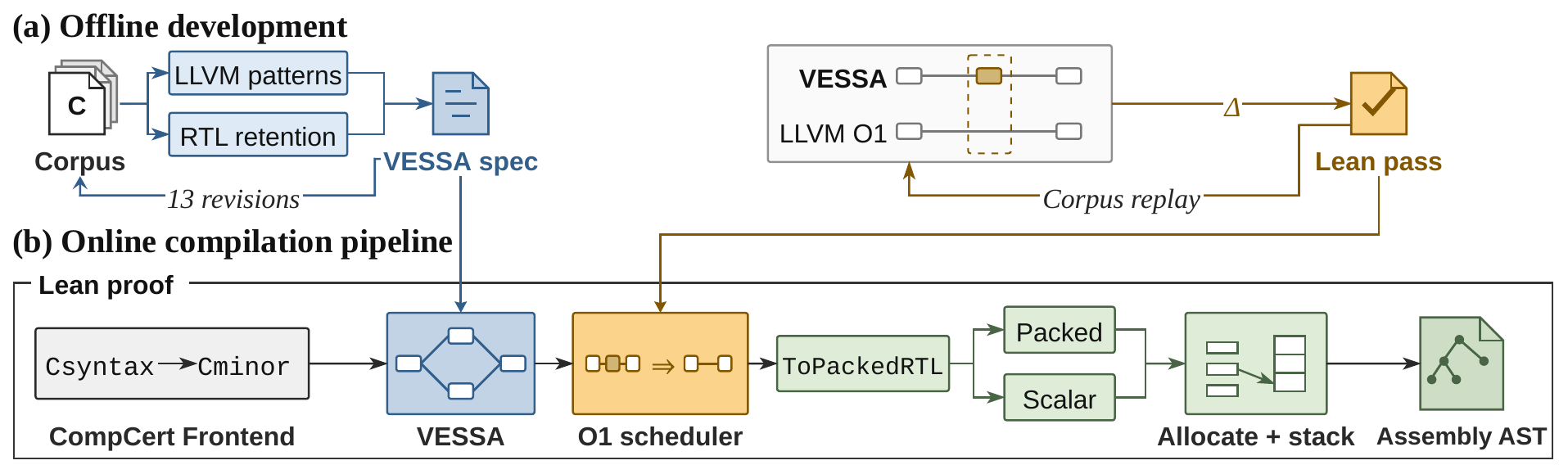}};
  \begin{scope}[x={(arch.south east)},y={(arch.north west)}]
    \node[anchor=west,font=\sffamily\bfseries\fontsize{7}{8.5}\selectfont,
          text=starBlue,fill=starPaleBlue!60,draw=starBlue!55,
          rounded corners=2pt,inner xsep=3.5pt,inner ysep=1.8pt,line width=0.5pt]
      at (0.248,0.902) {Agentic corpus-guided IR design};
    \node[anchor=west,font=\sffamily\bfseries\fontsize{7}{8.5}\selectfont,
          text=starGold,fill=starPaleGold!55,draw=starGold!60,
          rounded corners=2pt,inner xsep=3.5pt,inner ysep=1.8pt,line width=0.5pt]
      at (0.728,0.902) {Agentic delta refinement};
    \draw[draw=black!53,fill=white,rounded corners=1.1pt,line width=0.6pt]
      (0.62304,0.70096) rectangle (0.63871,0.73400);
  \end{scope}
\end{tikzpicture}
\vspace{-3pt}
\caption{\textbf{\sys architecture.} Corpus checks refine the \ir definition
(\S\ref{sec:star-design-loop}). Delta refinement (\S\ref{sec:delta-refinement})
uses IR differences ($\Delta$) to develop verified O1 passes. The frame marks
the backward simulation from decoded \texttt{Csyntax} to the returned assembly
AST.}
\label{fig:architecture}
\end{figure*}
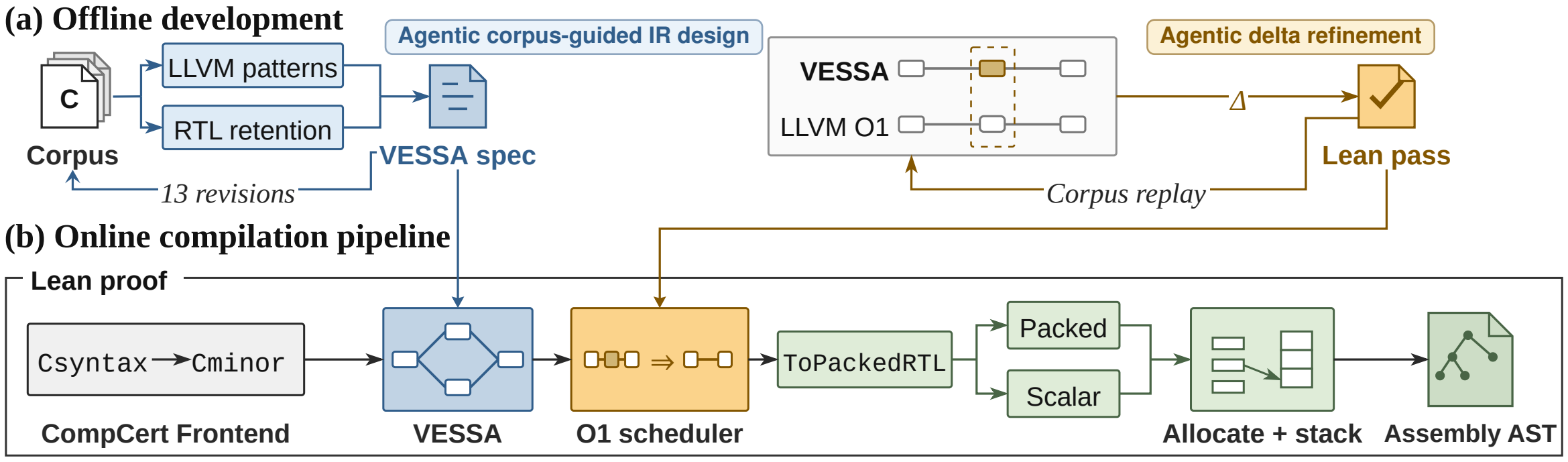

A long-standing orthodoxy in systems software holds that formal verification
and high performance are fundamentally at odds.
Formally verified systems, and verified compilers in particular (led by the
CompCert line~\cite{leroy2009compcert}), require substantial human effort to
construct and maintain, and historically deliver slower generated code than
mature unverified optimizing compilers such as Clang/LLVM~\cite{lattner2004llvm,clang}.
In practice, developers have been forced to choose between soundness and speed:
either accept the performance penalty of a certified toolchain or rely on an
aggressive, unverified optimizer whose subtle miscompilations can invalidate
source-level guarantees.

Rapid advances in agentic coding and theorem-proving workflows invite us
to revisit this trade-off.
As agents dramatically lower the engineering barrier to implementing and
mechanizing compiler passes, a deeper question comes into focus:
\emph{is the performance gap of verified C compilers an inherent consequence of
formal verification, or is it primarily a byproduct of engineering budget and
compiler architecture?}
Our findings point strongly to the latter: in the agentic era, verified systems
need not remain slow, provided we rethink where and how verified optimizations
live inside the compiler pipeline.

Historically, CompCert made a deliberate architectural choice to contain
proof-engineering effort: it performs most of its verified optimizations late
in the pipeline at the Register Transfer Language (RTL)
level~\cite{leroy2009compcert,compcertmanual}, \emph{after} instruction
selection has already taken place.
While working after selection simplifies individual pass proofs, this design
departs sharply from standard optimizing compilers such as LLVM, which first
run rigorous, architecture-independent optimizations on a typed static single
assignment (SSA) representation before lowering to target instructions.

Bringing that LLVM-style optimization philosophy into a CompCert-based compiler
therefore faces two fundamental obstacles.
First, \emph{the IR and semantic gap}: CompCert has neither an equivalent to
LLVM IR nor a ready insertion point for one, because RTL sits after instruction
selection (even in SSA-based
extensions~\cite{barthe2014compcertssa,monniaux2021licm}), where target
lowering has already erased high-level structure and baked in suboptimal
operand choices.
At the same time, LLVM transformations routinely rely on \texttt{poison},
\texttt{nsw}/\texttt{inbounds} flags, and alias metadata that have no
counterpart in CompCert's block memory model, partial arithmetic, or
trace-preserving failure semantics~\cite{leroy2012memory}, making a naive port
unsound.
Second, \emph{the sheer scale of modern optimization pipelines}: production
compilers like LLVM accumulate dozens of interacting passes over years; even
Clang~20.1.0's O1 pipeline runs 103 pass visits across 71 distinct pass names.
Migrating this body of optimizations into a certified compiler while
mechanizing a machine-checked proof for every transformation remains a
formidable engineering challenge even in the agentic era.

To overcome both obstacles, we design and build \sys
(Figure~\ref{fig:architecture}), a certified C compiler on
top of CompCert4Lean, an existing Lean port of CompCert~3.17~\cite{wang2026compcert4lean},
centered on \ir (\emph{Verified Explicit SSA}), a typed SSA IR.
\ir is constructed from \texttt{Cminor}, replaces CompCert's \texttt{CminorSel}
and \texttt{RTLgen} stages, and lowers directly to physical RTL.
At this boundary, passes see explicit block-argument SSA control flow,
reaching-definition edges, and recovered source layout facts \emph{before}
target lowering, while preserving CompCert's memory and execution semantics.
Crucially, \ir allows inherited CompCert operations, which delegate directly
to CompCert's original evaluators and simulation invariants, to coexist with
\emph{precise} typed integer, vector, and memory operations via explicit
pack/unpack bridges (\S\ref{sec:star-repr}).
A function can therefore selectively promote and optimize hot typed fragments
while reusing CompCert's existing semantics and proof machinery for unpromoted
operations, without needing to re-implement and re-prove every legacy C
operator or frontend pass.
For every successful Linux x86-64 compilation at O0, O1, or O2, \sys delivers
a machine-checked backward simulation in Lean from decoded CompCert C to the
returned assembly AST.

Designing \ir itself must balance two conflicting requirements: it must maintain
a near one-to-one structural correspondence with LLVM IR so modern
optimizations map cleanly onto it, yet remain compatible with CompCert's
semantics and backend so that verified optimizations survive lowering without
interference.
Rather than designing \ir purely by hand, we developed it through
\emph{agentic corpus-guided IR design} across 13 specification revisions.
On a fixed C benchmark corpus, agents evaluate each candidate \ir design along
two tracks: whether CompCert's unoptimized entry programs translate cleanly
into \ir and lower through the RTL backend (\emph{Track~A: integration and
compatibility}), and whether key optimizations observed under \texttt{clang
-O2} can be faithfully expressed under \ir's semantics and survive
instruction selection and register allocation (\emph{Track~B: expressiveness
and retention}).
Each discovered gap feeds directly into the next design revision.

This near one-to-one alignment with LLVM IR lets us tackle the second
obstacle, migrating and proving LLVM's 71 O1 passes, without attempting to
re-implement all of LLVM up front.
Instead, we start with straightforward strawman versions of the target passes
and apply \emph{agentic delta refinement} across a benchmark corpus.
By comparing \ir and LLVM IR side by side, with the agent bridging minor
structural differences, the workflow pinpoints where the two representations
diverge, diagnoses the missing optimization within the corresponding pass, and
synthesizes a generalized, deterministic enhancement to that pass in Lean
together with its backward-simulation proof.
Repeating this loop iteratively drives \sys's performance toward LLVM.

We evaluate \sys on Linux x86-64 across 209 CompCert and LLVM C workloads
and six larger SPEC CPU~2026 C workloads (1,016 to
232,586~LoC).
On the 209-workload suite, \sys \texttt{-O1} achieves an end-to-end geometric-mean
runtime of $1.105\times$ Clang~20.1.0 \texttt{-O1} (median $1.084\times$, P90
$1.358\times$), substantially outperforming both certified baselines: stock
CompCert~3.17 ($1.746\times$, P90 $2.800\times$) and CompCert4Lean
($1.642\times$, P90 $2.572\times$).
To isolate backend code-generation overhead, which was not our primary
optimization focus, we also lower identical frozen LLVM~O1 IR through \sys's
backend versus \texttt{llc -O1}, measuring a $1.117\times$ backend slowdown.
Holding \sys's backend fixed and comparing native \sys \texttt{-O1} against imported
LLVM~O1 IR yields $0.989\times$ geometric-mean runtime (median $1.015\times$,
P90 $1.177\times$), demonstrating near parity with LLVM~O1's middle-end
optimizations.
On the six SPEC CPU~2026 workloads (held out from IR design), 
\sys averages $1.171\times$ Clang on Test inputs and
$1.129\times$ on Train inputs, compared with $1.471\times$ and $1.474\times$
for CompCert~3.17 and $1.469\times$ and $1.487\times$ for CompCert4Lean.
Finally, to test portability beyond x86-64, we evaluate \sys's verified
AArch64/NEON backend on an Apple M2~Max across 28 handwritten \ir modules,
achieving $1.128\times$ Apple LLVM geometric-mean runtime.

In summary, this paper makes four contributions:
\begin{itemize}
\item \textbf{\ir: a typed SSA IR bridging mature optimization practice and
certified compilation semantics.}
We introduce \ir after \texttt{Cminor} (replacing CompCert's \texttt{CminorSel} and
\texttt{RTLgen} stages), giving passes LLVM-like typed SSA structure before
target lowering while preserving CompCert's memory and execution semantics.

\item \textbf{An agentic corpus-guided IR design methodology.}
We resolve the tension between LLVM expressiveness and CompCert compatibility
through an iterative agentic review loop across 13 specification revisions,
systematically surfacing expressiveness and backend-retention gaps on real C
benchmarks before locking in implementation.

\item \textbf{An agentic delta refinement framework for migrating LLVM
optimization passes.}
Exploiting \ir's near one-to-one structural alignment with LLVM IR, our
framework automatically migrates and proves LLVM optimization passes at scale
by iteratively enhancing strawman passes from side-by-side IR divergences.

\item \textbf{End-to-end implementation and evaluation.}
We implement \sys on CompCert4Lean as a complete certified C to x86-64 compiler
(alongside a verified AArch64/NEON backend) that substantially outperforms
CompCert and achieves near parity with Clang/LLVM's O1 middle-end
optimizations.
\end{itemize}

%-------------------------------------------------------------------------------
\section{Background and Overview}
\label{sec:overview}
%-------------------------------------------------------------------------------

\subsection{CompCert Background}
\label{sec:background}

\noindent\textbf{Certified compilation and backward simulation.}
\sys builds on CompCert4Lean~\cite{wang2026compcert4lean}, a Lean~4 port of
CompCert~3.17~\cite{leroy2009compcert,compcertmanual} that compiles a large
ISO~C subset to assembly with a machine-checked guarantee against
miscompilation.
Formally, this \emph{backward simulation} ensures that for any defined source
program, every observable behavior of the compiled assembly (I/O, external
calls, termination, or divergence) is permitted by the source.
Because simulations compose transitively, proving one per pass yields the
end-to-end theorem.

\noindent\textbf{CompCert's pipeline vs.\ LLVM.}
CompCert lowers C across three stages:
\begin{itemize}
\item \textbf{Frontend (\texttt{Csyntax} $\to$ \texttt{Clight} $\to$
\texttt{Csharpminor} $\to$ \texttt{Cminor}).}
Parses C into \texttt{Csyntax}, extracts side effects (\texttt{Clight}), lays
out structs and locals as stack-frame byte offsets (\texttt{Csharpminor}), and
emits \texttt{Cminor}, a target-independent structured IR with typed memory
accesses.

\item \textbf{Middle-end (\texttt{CminorSel} $\to$ \texttt{RTLgen} $\to$ RTL).}
Selects target instructions and addressing modes (\texttt{CminorSel}), then
builds a control-flow graph (CFG) in Register Transfer Language (RTL) over
virtual pseudo-registers, where CompCert runs most verified scalar
optimizations.

\item \textbf{Backend (allocation, stacking, \texttt{Asm}).}
Allocates physical registers and spill slots, lays out stack frames, and emits
an assembly AST (\texttt{Asm}) for the host assembler and linker.
\end{itemize}
Unlike Clang/LLVM~\cite{lattner2004llvm,clang}, which optimizes \emph{before}
instruction selection on a typed Static Single Assignment (SSA) IR (one static
definition per value, reconciled at joins), CompCert optimizes after
\texttt{CminorSel}.
This placement eases pass proofs, but target lowering has already obscured
high-level structure.

\noindent\textbf{Memory model, values, and failure semantics.}
Porting LLVM passes is further constrained by CompCert's semantics.
Instead of a flat byte array, CompCert's block memory
model~\cite{leroy2012memory} tracks disjoint allocated blocks, block--offset
pointers $(b,\delta)$, and per-byte permissions granted on allocation and
revoked on deallocation.
Memory accesses specify a typed \emph{chunk} (e.g., \texttt{s8}, \texttt{u8}):
\texttt{Mem.loadv} returns \texttt{Some v} on a valid read from memory~$m$ at
pointer~$p$, or \texttt{None} if $p$ is invalid, misaligned, or unreadable.
Cells hold concrete bytes, pointer fragments, or uninitialized data whose reads
yield \texttt{Vundef}.
Whereas LLVM relies on \texttt{poison}, \texttt{nsw}/\texttt{inbounds} flags,
and alias metadata that often treat edge cases as global undefined behavior,
CompCert enforces strict trace-prefix preservation on \texttt{Vundef} and stuck
states.
A verified pass therefore cannot introduce earlier faults that truncate prior
I/O, nor assume unproved aliasing or non-overflow facts.

\subsection{\sys Architecture Overview}
\label{sec:sys-overview}

Figure~\ref{fig:architecture} shows how \sys adds LLVM-style middle-end
optimization atop CompCert4Lean while enforcing a hard boundary between
\emph{offline agentic development} (panel~a) and the \emph{online compilation
pipeline} (panel~b): AI agents and LLVM never run at compile time or enter the
compiler's trusted computing base (TCB).

\noindent\textbf{Online compilation pipeline.}
On Linux x86-64, \sys executes purely deterministic Lean code covered by a
single machine-checked backward simulation from decoded \texttt{Csyntax} to the
returned assembly AST (framed in Figure~\ref{fig:architecture}b).
\sys reuses CompCert4Lean's verified frontend through \texttt{Cminor}, then
replaces \texttt{CminorSel} and \texttt{RTLgen} with \ir, our pre-selection
typed SSA IR (\S\ref{sec:star}).
Checked construction flattens \texttt{Cminor} into \emph{block-argument SSA}
(where basic blocks declare typed parameters bound simultaneously along incoming
edges instead of $\phi$-nodes) while verifying SSA well-formedness and
\texttt{Cminor} correspondence.
Explicit \texttt{pack}/\texttt{unpack} bridges (\S\ref{sec:star-repr}) let
legacy CompCert operators coexist with precise typed integer, vector, and memory
operations so hot regions can be promoted selectively.

Next, the \emph{O1 scheduler} (\S\ref{sec:opt-interface}) applies proof-bearing
passes and falls back to an earlier verified revision if a candidate exceeds
backend resource budgets or target capabilities.
Finally, \texttt{ToPackedRTL} (\S\ref{sec:impl-backend}) lowers scalar and SIMD
operations directly to physical RTL; eligible scalar units project onto
CompCert's verified \emph{Scalar} backend while packed units use \sys's verified
\emph{Packed} backend, both running register allocation and stack layout
(\texttt{Allocate~+~stack}) to emit \texttt{Asm}.

\noindent\textbf{Offline agentic development.}
Agents and LLVM shape the compiler strictly offline in two loops
(Figure~\ref{fig:architecture}a).
During \emph{corpus-guided IR design} (left), agents test candidate \ir specs on
a fixed C corpus for LLVM-pattern expressiveness and backend RTL retention,
converging over 13 revisions (\S\ref{sec:star-design-loop}).
During \emph{agentic delta refinement} (right), comparing \ir against LLVM~O1 IR
isolates hot-function divergences ($\Delta$) and guides agents to synthesize
generalized, deterministic Lean passes with backward-simulation proofs,
validated by corpus replay before entering the O1 scheduler
(\S\ref{sec:delta-refinement}).

\subsection{End-to-End Example: Load Folding}
\label{sec:walkthrough}

\begin{figure}[t]
\centering
\begin{tikzpicture}[star diagram]
  \node[star head] at (1,6) {C};
  \node[star code] at (17,6) {k = bmBc[(unsigned char)y[j + m - 1]];};

  \fill[black!8] (43,18) rectangle (136,33);
  \fill[starPaleGold] (139,18) rectangle (238,33);
  \node[star head] at (48,25.5) {Before};
  \node[star head] at (144,25.5) {After cleanup};
  \node[star head] at (1,45) {\ir};
  \node[star code] at (48,45) {s = load.s8 p};
  \node[star code] at (48,57) {t = cast.u8 s};
  \node[star code] at (144,45) {t = load.u8 p};
  \draw[star rule] (1,67) -- (238,67);

  \node[star head] at (1,79) {x86-64};
  \node[star code] at (48,79) {movsbl M, \%esi};
  \node[star code] at (48,91) {movzbl \%sil, \%esi};
  \node[star code] at (144,79) {movzbl M, \%esi};

  \draw[star rule] (1,101) -- (238,101);
  \node[star head] at (1,112) {Runtime};
  \node[anchor=west] at (48,112) {3.19\,s};
  \node[anchor=west] at (144,112) {2.86\,s};

  \fill[starPaleBlue] (1,124) rectangle (238,155);
  \node[star head] at (7,132) {Block-memory load identity};
  \node[anchor=west] at (7,146) {$\mathrm{Mem.loadv}_{\mathrm{u8}}(m,p)
    = \mathrm{map}\bigl(\mathrm{zext}_{8},\,\mathrm{Mem.loadv}_{\mathrm{s8}}(m,p)\bigr)$};
\end{tikzpicture}
\caption{\textbf{Folding byte loads in \texttt{netbench-url}.}
At both sites in \texttt{boyer\_moore}, the adjacent cast is the signed
load's sole use; \texttt{M} denotes \texttt{0(\%rdi,\%rsi,1)}.
In the Lean identity, \texttt{map} applies 8-bit zero-extension
($\mathrm{zext}_{8}$) to a successful read (\texttt{Some v}) while preserving
failures (\texttt{None}) and \texttt{Vundef} bytes.}
\label{fig:narrow-load}
\end{figure}

\noindent\textbf{Redundant loads and pre-selection \ir.}
Figure~\ref{fig:narrow-load} traces a single certified rewrite through \sys's
online pipeline for Boyer--Moore search (\texttt{boyer\_moore}) in
\texttt{netbench-url}.
At two hot lookup sites, the C source reads a signed \texttt{char} buffer and
immediately casts to \texttt{unsigned char}.
CompCert's frontend lowers each site to a signed 8-bit load (\texttt{s8})
followed by an unsigned cast (\texttt{u8}); without middle-end folding, this
emits a redundant \texttt{movsbl}/\texttt{movzbl} pair that sign-extends and
immediately discards the sign bits.
Lowering \texttt{Cminor} directly to \ir before instruction selection exposes
the adjacent target-independent rows \texttt{s = load.s8 p} and
\texttt{t = cast.u8 s}, while SSA def--use edges certify that the cast is
\texttt{s}'s sole use with no intervening store or external call.

\noindent\textbf{Proving the fold under CompCert semantics.}
Offline delta refinement compares this \ir IR against Clang/LLVM~O1, flagging
the divergence $\Delta$ where LLVM folds both rows into \texttt{t = load.u8 p}.
In \sys, a verified narrow-load pass (generalized to widths $w \in \{8,16\}$)
closes the gap.
Proving backward simulation is subtler than matching address~\texttt{p}: the
rewrite must preserve faulting reads (invalid, misaligned, or
unreadable~\texttt{p}), \texttt{Vundef} or pointer-fragment cells, and memory
state across the two rows.
Because \texttt{s8} and \texttt{u8} enforce identical size, alignment, and
read-permission checks, \ir's adjacency (unchanged~$m$) and single-use checks
discharge every case via the block-memory identity in
Figure~\ref{fig:narrow-load}.
Specifically, the pass rewrites \texttt{cast.u8} into \texttt{load.u8~p} and
lets subsequent verified dead-code elimination remove the dead
\texttt{load.s8~p} (Appendix~\ref{app:opt-examples} of the supplementary
material).

\noindent\textbf{Backend retention and end-to-end payoff.}
Because folding occurs before instruction selection, \texttt{ToPackedRTL} lowers
\texttt{load.u8~p} directly into a single memory-operand \texttt{movzbl M, \%esi}.
As a scalar unit, \texttt{boyer\_moore} projects onto CompCert's Scalar RTL
backend, where \texttt{Allocate + stack} preserves the memory operand rather
than reintroducing a move, eliminating both redundant \texttt{movsbl}
instructions from the emitted x86-64 \texttt{Asm}.
Composing the per-stage proofs from decoded \texttt{Csyntax} to \texttt{Asm}
yields \sys's end-to-end backward simulation, reducing median
\texttt{netbench-url} runtime from 3.19\,s to 2.86\,s.

%-------------------------------------------------------------------------------
\section{\ir: Pre-Selection Typed SSA}
\label{sec:star}
%-------------------------------------------------------------------------------

\ir is the intermediate representation on which \sys's middle-end
optimizations operate.  It cannot adopt LLVM IR verbatim, primarily because
CompCert's block memory model (and secondarily its value and trace-preserving
failure semantics) conflicts with LLVM's semantic assumptions.  Instead, \ir
balances two conflicting requirements (\S\ref{sec:intro}): maintaining a near
one-to-one structural correspondence with LLVM IR so modern optimizations map
cleanly onto it, while remaining compatible with CompCert's semantics and
backend so verified optimizations survive lowering.  Because \ir enters after
\texttt{Cminor} (with mutable locals and a single byte-addressed stack block
per function), achieving this requires recovering explicit value flow and
stack-layout provenance, letting typed scalar and vector operations coexist
with CompCert's legacy evaluators, and preserving CompCert's memory and
execution semantics.  This section presents \ir's core abstractions and
semantic invariants.

\subsection{Placing \ir Before Instruction Selection}
\label{sec:star-placement}

Where an IR sits in a verified compiler determines both which existing proofs
it can reuse and how effectively it can leverage mature optimization
ecosystems.  Pre-selection typed SSA is not the only conceivable way to
optimize C code, but it is the high-leverage fast track for \sys: it lets
target-independent transformations run before target lowering freezes machine
idioms, and it establishes the near one-to-one structural correspondence with
LLVM IR needed to systematically migrate LLVM's O1 passes via agentic delta
refinement (\S\ref{sec:delta-refinement}).  In stock CompCert, neither adjacent
endpoint provides that alignment: \texttt{Cminor} uses structured statements
(\texttt{loop}, \texttt{block}/\texttt{exit}) and mutable locals that obscure
reaching definitions, whereas RTL sits after \texttt{CminorSel} has already
committed computations to target opcodes, compare-and-branch forms, and machine
addressing modes.

We evaluated three architectural alternatives.  First, a
\texttt{Cminor} $\to$ SSA $\to$ \texttt{Cminor} round trip retains CompCert's
instruction selector, but erodes optimizations and adds proof overhead: any
pass that reshapes control flow (such as loop rotation or placing values on
CFG edges) must re-encode its edited CFG into structured statements and
labels, after which \texttt{CminorSel} reconstructs expression trees.  Beyond
the heavy proof effort of CFG re-structuring, this round trip risks undoing the
CFG and expression shapes the optimizer just produced, and
\texttt{Cminor}/\texttt{CminorSel} would still require substantial extensions
to carry typed and SIMD operations without scalarizing them.

Second, extending RTL or round-tripping RTL through
SSA~\cite{barthe2014compcertssa,monniaux2021licm} shows that scalar passes such
as dominance-based CSE and LICM can operate post-selection, but forfeits the
LLVM fast track and multiplies engineering effort.  Because target lowering has
already folded compound addresses and fixed register-width operators, RTL
breaks structural correspondence with LLVM IR.  That makes side-by-side IR
diffing and systematic migration of LLVM's O1 passes infeasible, forcing
target-specific optimizations to be redesigned from scratch at much higher
engineering and proof cost while leaving high-level transforms (loop
restructuring, vectorization) awkward to express and retain.

\ir therefore takes a third path: pre-selection typed SSA after
\texttt{Cminor}, lowering directly to physical RTL.  It replaces CompCert's
\texttt{CminorSel} and \texttt{RTLgen} stages with checked SSA construction,
verified middle-end passes, and direct lowering (\texttt{ToPackedRTL}) to
target-selected extended RTL over scalar and 128-bit vector virtual
registers (which we term \emph{physical RTL}, prior to register allocation;
\S\ref{sec:impl-backend}).  This placement reuses CompCert's entire verified
C-to-\texttt{Cminor} frontend, avoids \texttt{Cminor} round-trip erosion, and
preserves the pre-selection LLVM alignment that unlocks agentic delta
refinement.  The price is a new entry simulation from \texttt{Cminor} and a new
lowering proof to RTL; the payoff is a practical fast track to LLVM-caliber
middle-end optimization without compromising verification.

\subsection{\ir Representation and Construction}
\label{sec:star-repr}

\begin{figure}[t]
\centering
\begin{tikzpicture}[star diagram]
  \node[star box,fill=black!5,minimum width=99bp,minimum height=18bp]
    (entry) at (75,10) {\texttt{entry(flag, x, y)}};
  \draw[star flow] (entry.west) -- (8,10) -- (8,49);
  \draw[star flow] (entry.east) -- (142,10) -- (142,49);
  \node[anchor=west] at (13,32) {true \enspace\texttt{(x,y)}};
  \node[anchor=east] at (137,32) {false \enspace\texttt{(y,x)}};

  \fill[black!6] (1,49) rectangle (149,66);
  \fill[starPaleBlue] (1,66) rectangle (149,119);
  \draw[draw=black!76,line width=.55bp] (1,49) rectangle (149,155);
  \draw[star rule] (1,66) -- (149,66) (1,119) -- (149,119);
  \node[star code] at (7,57) {\textbf{join}(a: ccval, b: ccval)};
  \node[star code] at (7,75)  {u = unpack.i32 a};
  \node[star code] at (7,87)  {v = unpack.i32 b};
  \node[star code] at (7,99)  {w = mul.i32 u, v};
  \node[star code] at (7,111) {z = pack.i32 w};
  \draw[draw=starBlue,line width=.6bp] (153,67) -- (156,67) -- (156,118) -- (153,118);
  \node[anchor=west,text=starBlue,align=left] at (162,93) {Promoted i32\\multiplication};

  \node[star code] at (7,129) {r = call observe(a, z)};
  \node[star code] at (7,146) {return r};
  \node[star box,minimum width=46bp,minimum height=18bp] (callee) at (209,129)
    {\texttt{observe}};
  \draw[star flow] (149,129) -- (callee.west);
  \draw[star flow] (callee.south) -- (209,146) -- (149,146);
  \node[star note,fill=white,inner xsep=2bp] at (178,146) {resume};
\end{tikzpicture}
\caption{\textbf{Block arguments and typed arithmetic in \ir.}
Each branch in this schematic \ir CFG binds \texttt{(a,b)} simultaneously.
The shaded rows bridge CompCert values (\texttt{ccval}) to \texttt{i32} and back.
For $(x,y)=(2,3)$, the call receives $(2,6)$ or $(3,6)$. Its saved
continuation binds \texttt{r} and resumes at \texttt{return r}.}
\label{fig:block-arguments}
\end{figure}
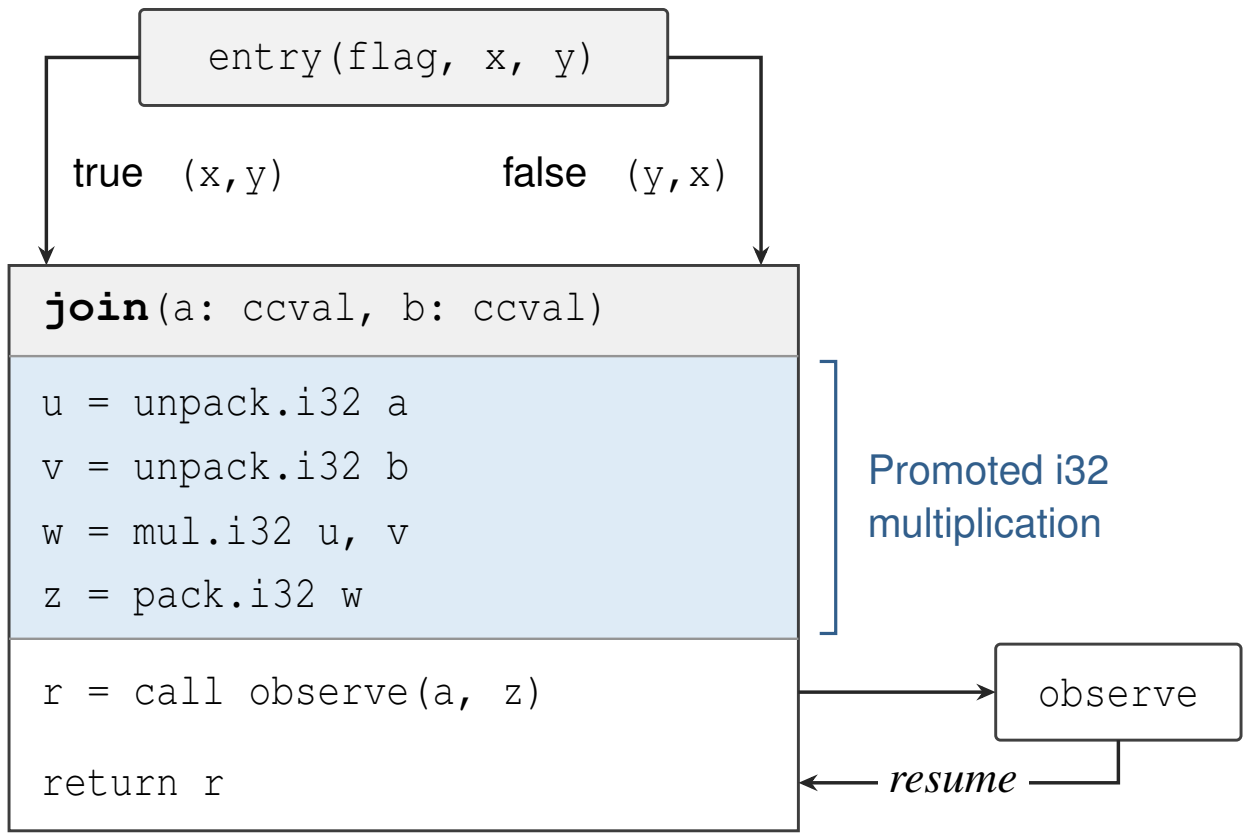

\noindent\textbf{Block arguments and parallel edges.}
Figure~\ref{fig:block-arguments} illustrates \ir's function representation.
Each basic block consists of a sequence of instruction rows and a terminator,
and may declare typed block parameters.  Every incoming CFG edge supplies an
argument tuple to its destination's parameters, playing the role of
$\phi$-nodes without edge-lookup ambiguity: in Figure~\ref{fig:block-arguments},
both arms of the branch target \texttt{join(a,b)} with their own explicit
tuples, \texttt{(x,y)} and \texttt{(y,x)}.  Edge arguments are evaluated
simultaneously in the predecessor environment before any destination parameter
is bound (e.g., passing \texttt{(y,x)} to \texttt{(x,y)} on a loop backedge
cleanly swaps values), giving RTL lowering a single boundary to break move
cycles with temporary snapshots (\S\ref{sec:impl-backend}).  At a call instruction (such as
\texttt{r = call observe(a, z)}), execution suspends the caller frame with an
explicit resumption continuation pointing to the next row (\texttt{return r})
and binds \texttt{r} only when the callee returns, ensuring a return value is
never in scope prematurely.

\noindent\textbf{Compatible and precise operations.}
To avoid re-specifying all 73 \texttt{Cminor} operators, memory chunks, and
builtins up front, \ir lets two instruction families coexist: \emph{compatible}
rows operate on \texttt{ccval} (CompCert's tagged value union) and delegate
directly to CompCert's original evaluators, whereas \emph{precise} rows fix
explicit bit widths and domains for LLVM-like scalar, vector, and memory
optimizations.  Explicit \texttt{unpack} and \texttt{pack} bridges connect the
two domains (shaded in Figure~\ref{fig:block-arguments}), allowing checked
promotion to wrap hot arithmetic or SIMD loops (e.g., \texttt{mul.i32}) in
typed bridges while leaving volatile accesses, calls, and cold legacy
operations untouched.
Because \texttt{unpack.i32} maps non-\texttt{Vint} carriers to the typed
unknown $U_{32}$ (which \texttt{pack.i32} maps to \texttt{Vundef}), canceling
\texttt{unpack} after \texttt{pack} is always valid on \texttt{i32}, whereas
canceling \texttt{pack} after \texttt{unpack} requires proving the input is
already a 32-bit integer (or \texttt{Vundef}).

\noindent\textbf{Checked construction.}
\sys builds \ir from \texttt{Cminor} in two verified steps.  First, a verified
flattening pass lowers \texttt{Cminor} expressions and structured control flow
into a mutable-variable CFG.  A predecessor-free prologue binds parameters in
CompCert's assignment order and initializes locals to \texttt{Vundef} before
jumping to the body, preventing backward \texttt{goto}s from re-entering
initialization, while resolving labels, preserving \texttt{switch} arm order,
threading call continuations, and coalescing straight-line single-predecessor
blocks.

Second, SSA conversion replaces mutable locals with immutable SSA bindings
using backward liveness (iterated to a fixed point across loop backedges),
materializing block parameters only for live incoming locals and pruning dead
edges.  Rather than proving the iterative liveness and renaming algorithm
directly, \sys follows CompCert's verified translation-validation pattern (as
used for register allocation~\cite{leroy2009compcert}): Lean proves a
deterministic \emph{checker} sound once ahead of time, not the converter
itself.  Because ordinary SSA well-formedness (unique definitions, types, and
dominance) is too weak (a bug passing the wrong in-scope \texttt{i32} along an
edge is still valid SSA), the converter emits a lightweight witness of
per-block renamings, and the verified checker replays every instruction,
operand, binder, terminator, and incoming edge environment against the
flattened mutable CFG; whenever it accepts, backward simulation follows
immediately.

\noindent\textbf{Fact provenance.}
Because \texttt{Cminor} merges all stack-allocated locals into a single stack
block, source-level variable boundaries are erased before \ir is constructed.
To recover local non-aliasing evidence without moving SSA into the C frontend,
\sys exports disjoint stack-frame byte intervals from CompCert's
pre-\texttt{Cminor} stage (\texttt{Csharpminor}).  Because static layout
disjointness alone does not survive subsequent \ir optimizations or unknown
calls, \ir ties certified facts to an IR revision and program point,
automatically invalidating stale facts on any edit unless a pass proof
transports them.

\noindent\textbf{Unified memory and addressed pointers.}
\ir executes directly over CompCert's block memory~\cite{leroy2012memory}
without a separate LLVM heap: compatible loads/stores and precise scalar,
128-bit vector, and bulk-memory codecs read and write the exact same byte
cells, allowing them to interleave freely without state marshaling.  Legality
remains tied to exact byte footprints: a predicated vector load checks only
active lanes, never touching out-of-bounds bytes.  For systems C code that
casts pointers to integers (e.g., pointer hashing in \texttt{SPASS} or
alignment checks), \ir's addressed semantics additionally requires block base
addresses to commute with memory injections $b \mapsto (b', \delta)$ when
inlining or stacking packs blocks into one frame, i.e.,
$\mathrm{base}_{S}(b) = \mathrm{base}_{T}(b') + \delta$ over the object's live
range.

\noindent\textbf{Typed unknowns and partial operations.}
\ir separates defined values, typed unknowns ($U_w$ in precise rows,
corresponding to \texttt{Vundef}), and stuck transitions (semantic failure) so
that operator domains match hardware lowering: $U_{32}+1$ steps to $U_{32}$,
whereas precise division requires known operands and a nonzero divisor (so
$U_{32}/2$ and $7/0$ are stuck, and x86 \texttt{idiv} must guard
$\mathrm{MIN}/(-1)$).  Because CompCert's backward simulation preserves
observable event prefixes (including volatile accesses and external calls),
passes cannot hoist potentially failing arithmetic or loads across observable
calls or onto zero-trip loop preheaders unless they prove non-failure under
\ir's operational semantics; LLVM flags and metadata (\texttt{nsw},
\texttt{inbounds}, \texttt{noalias}, TBAA) are never imported as axioms.

\subsection{Agentic Corpus-Guided IR Design}
\label{sec:star-design-loop}

Designing \ir required resolving a persistent tension: structural closeness to
LLVM IR makes optimization opportunities easy to spot and migrate, whereas
fidelity to CompCert simplifies frontend/backend proofs and prevents
optimizations from being undone during lowering.  Before freezing \ir for
compiler implementation, we drove 13 iterative specification revisions
(v1--v13) against CompCert's 29-program \texttt{small-tests} performance corpus
(101 unique C source files spanning scalar kernels, three compressors, a
raytracer, and \texttt{SPASS}).  Coding agents reviewed candidate
specifications along two tracks, combining corpus-wide compilation with manual
translations of hot functions and executable Lean boundary witnesses.
\emph{Track~A} tested integration and compatibility by mapping CompCert4Lean's
\texttt{Cminor} entry programs into candidate \ir and tracing lowering to RTL.
\emph{Track~B} tested expressiveness and retention by compiling the same C
programs with \texttt{clang -O2}, encoding the observed optimizations under
\ir's semantics, and checking whether the gains survive instruction selection
and register allocation.  Agents acted strictly during offline specification
design; the resulting compiler is fully deterministic.

Five concrete design shifts consolidated by v13 illustrate how corpus evidence
shaped \ir (detailed in Appendix~\ref{app:star-revisions}).
First, Track~B reviews of packed double multiplies (\texttt{mulpd}) in
\texttt{nbody} exposed silent scalarization and call-boundary spills, leading
v1--v2 to require explicit target support checks and full-width vector spills
across calls so SIMD gains survive register allocation.
Second, six \texttt{clang -O2} three-way comparisons in \texttt{qsort} and
\texttt{SPASS} showed that a two-test expansion could observe an undefined
operand twice, motivating single-evaluation \texttt{scmp}/\texttt{ucmp}
primitives in v3--v4.
Third, Track~A/B analysis of mixed pointer and integer carriers (e.g.,
\texttt{fib}) established the compatible \texttt{ccval} identity route covering
all 73 scalar \texttt{Cminor} operators, paired with explicit
\texttt{unpack}/\texttt{pack} bridges for selectively promoted hot loops
(v10--v11).
Fourth, fusing adjacent double-field loads in the raytracer's \texttt{vlength2}
motivated carrying \texttt{Csharpminor} field layouts into revision-indexed
stack-frame intervals (v11--v13).
Finally, boundary counterexamples in \texttt{fft} led v13 to require known
operands for precise integer division and remainder (rejecting $U_{32}/2$ so
lowering can emit direct machine divide instructions without runtime tags)
while cleanly decoupling language semantics from target lowering
capabilities.  Section~\ref{sec:opt} shows how this representation supports
systematic migration of certified optimizations.

%-------------------------------------------------------------------------------
\section{Agentic Delta Refinement}
\label{sec:opt}
\label{sec:delta-refinement}
%-------------------------------------------------------------------------------

% \begin{figure*}[t]
% \centering
% \input{figures/delta-refinement}
% \caption{\textbf{Offline delta refinement.} The first mismatch ($\Delta$) in a
% hot function guides the rewrite in Figure~\ref{fig:narrow-load}. The agent
% proves the rule under \ir's semantics and checks that it survives lowering
% on corpus replay.}
% \label{fig:delta-refinement}
% \end{figure*}

Placing \ir before instruction selection makes LLVM-style middle-end
optimizations expressible, yet \emph{scale} remains prohibitive: Clang~20.1.0's
non-LTO \texttt{-O1} pipeline executes 103 pass visits across 71 distinct pass
names, and hand-proving an equivalent certified suite up front is impractical.
Instead, \sys exploits \ir's structural alignment with LLVM IR to grow
certified passes iteratively where real workloads demand them via offline
\emph{agentic delta refinement} (Figure~\ref{fig:architecture}), paired
with an online \emph{proof-bearing O1 scheduler} (\S\ref{sec:opt-interface})
that composes verified edits under resource budgets with guaranteed baseline
fallback.

\noindent\textbf{Reference schedule and strawman baseline.}
We anchor \sys's optimizer to a pinned Clang~20.1.0 \texttt{-O1} pass-manager
trace on x86-64 (103 numbered visits across 71 distinct pass names; standalone
\texttt{opt} runs 102 visits across 70 names, omitting Clang's
\texttt{declare-\allowbreak to-\allowbreak assign} slot~3).  Each visit occupies a fixed position and
traversal scope (module, call-graph strongly connected component (SCC),
function, or loop).  Not all 71 names perform IR rewrites: several manage
analyses, infer attributes, emit remarks, or handle coroutine/instrumentation
hooks inert on C programs.  We initialize every slot in Lean with a verified
identity or lightweight strawman pass (for instance, folding simple local
constants or adjacent \texttt{i32} mask/bridge pairs) while recording explicit
per-slot visit receipts.  Starting from a complete 103-slot skeleton ensures
that pass-ordering interactions (such as cleanup passes running between
inlining and loop rotation) mirror LLVM's schedule from day one
(\S\ref{sec:eval-rewrites}).

\noindent\textbf{Side-by-side IR divergence loop.}
With the skeleton in place, offline pass development proceeds through a
four-stage loop across our 210-workload LLVM/CompCert development corpus:
\begin{enumerate}
\item \textbf{Compare O1 traces.}
For a workload where \sys trails Clang~\texttt{-O1}, diagnostic stage capture records
\sys's per-visit \ir IR alongside Clang's pass-by-pass LLVM~O1 IR and
generated assembly.  To compare the two compilers without requiring strict
syntactic identity, our comparison tooling normalizes arbitrary SSA value IDs
and block order, pairs source functions and loops (accounting for cloning and
inlining), and uses the coding agent to bridge routine surface differences
such as \ir's block arguments versus LLVM's $\phi$-nodes or explicit
\texttt{pack}/\texttt{unpack} bridges.  Scanning hot functions locates the
\emph{first divergence} ($\Delta$) where an LLVM pass simplifies a computation
that \sys's corresponding slot leaves unoptimized.

\item \textbf{Refine the pass.}
Given $\Delta$, the agent diagnoses the missing transformation in that pass
slot and separates \emph{structural pattern matching} from \emph{semantic
preconditions}.  Crucially, the agent cannot copy LLVM's rule verbatim whenever
LLVM relies on \texttt{poison}, \texttt{nsw}/\texttt{inbounds} flags,
\texttt{freeze}, or TBAA/\texttt{noalias} metadata.  Instead, it restates the
rule as a general, benchmark-independent transformation on \ir and identifies
the semantic side conditions required to make it sound, such as carrier
checks, memory-chunk identities, disjointness of global blocks or
\texttt{Csharpminor} stack intervals, or non-failure guards before observable
calls.

\item \textbf{Validate.}
Every candidate pass enhancement must clear three automated gates before
acceptance: (i)~a kernel-checked \emph{Lean proof} discharging the
transformation's backward-simulation obligation under \ir's semantics (with
zero custom axioms); (ii)~focused positive and negative \emph{regressions}
verifying that the matcher fires on the intended family and refuses unsafe
variants (e.g., intervening stores, aliasing, or extra uses); and
(iii)~\emph{x86-64 code} and corpus-replay checks confirming that the saving
survives \texttt{ToPackedRTL} instruction selection and register allocation to
improve actual runtime rather than merely shrinking static IR row counts.  If
any check fails (for example, a Lean proof obligation exposes an unhandled
\texttt{Vundef} case, or lowering reveals extra register pressure), feedback
returns directly to pass refinement.

\item \textbf{Commit pass.}
Once all three gates pass, the deterministic Lean pass and its proof are
committed to the O1 scheduler, and the loop advances to the next corpus
divergence.
\end{enumerate}

\noindent\textbf{Strict dev-time versus compile-time boundary.}
Delta refinement keeps AI agents and LLVM entirely outside \sys's trusted
computing base.  LLVM traces serve purely as an offline oracle of optimization
hypotheses, and agents act purely as offline authors of Lean code and proofs.
When compiling a user program, \sys invokes neither an LLM nor LLVM: it runs
compiled, deterministic Lean passes whose rewrites are admitted only when their
proved legality preconditions hold.

\noindent\textbf{Examples of migrated optimizations.}
Delta refinement scales across program scopes, from local rewrites to
whole-program transformations (detailed in Appendix~\ref{app:opt-examples}).
Within a block, \sys folds adjacent signed narrow loads and casts
(\texttt{instcombine}/\texttt{adce}) and eliminates redundant scalar reloads
using global block disjointness (\texttt{early-cse}).
Across loops, verified \texttt{loop-rotate} and \texttt{loop-load-elim}
restructure latches with termination ranks and forward array stores across
backedges, while first-iteration peeling hoists invariant loop stores.
Interprocedurally, \texttt{inline} splices callees with explicit logical frame
scopes backed by disjoint caller intervals and validates prevailing-definition
assumptions against the final ELF symbol table.

\subsection{Optimizer Interface and Composition}
\label{sec:opt-interface}

\begin{figure}[tb]
\centering
\input{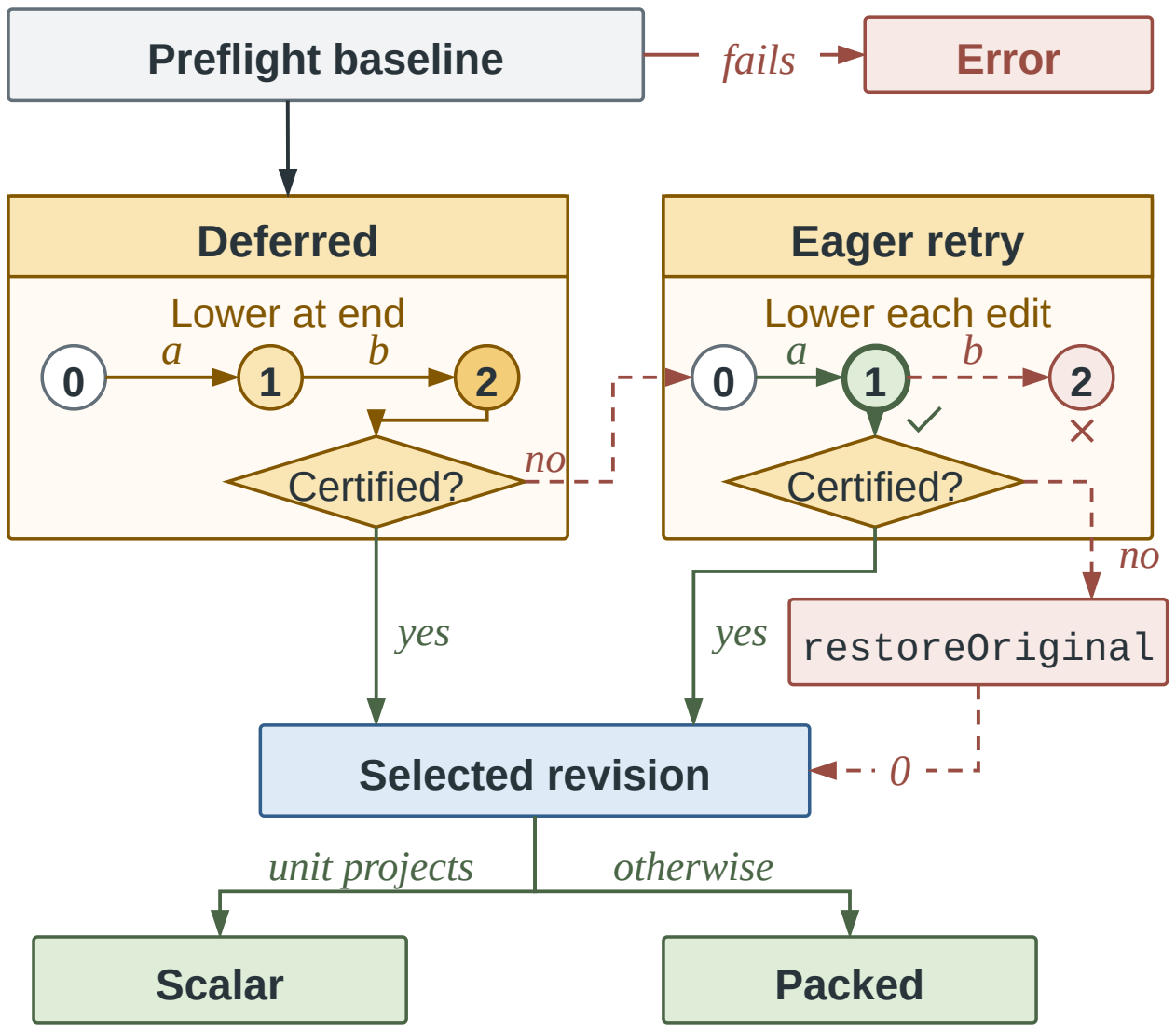}
\caption{\textbf{Native O1 scheduling and fallback.} Starting from baseline~0,
edits $a$ and $b$ produce revisions~1 and~2. If lowering~2 fails, eager replay
can retain~1. A final refusal restores~0. The selected unit uses the scalar
emitter when it projects, or the packed emitter otherwise.}
\label{fig:scheduler}
\end{figure}

Scaling verified optimization to 103 pass visits requires an optimizer
architecture where untrusted heuristics, semantic proofs, and backend resource
limits compose cleanly without entangling correctness with cost models
(Figure~\ref{fig:scheduler}).

\noindent\textbf{Decoupling proposal, soundness, and profitability.}
Each pass visit in \sys separates three concerns: (1)~\emph{candidate
discovery}, which may use fast untrusted caches, bitsets, or use-count indexes
to locate potential rewrite sites; (2)~\emph{semantic legality}, which checks
that the site satisfies the rewrite's proved legality preconditions (including
verifying that any cached producer index actually points to the claimed row at
the current IR revision); and (3)~\emph{profitability and budgets}, which
enforce per-function instruction-growth bounds and module-wide work ledgers.
An accepted transformation produces a \texttt{Proposal} indexed by the current
program, packaging the revised \ir IR, growth accounting, and its local
simulation proof.  If a heuristic or budget declines an edit, the pass simply
returns the unchanged IR; cost estimates never appear inside any semantic
theorem premise.

\noindent\textbf{Proof-bearing edit histories.}
Unlike a fixed straight-line pipeline, a production optimizing compiler runs
different subsets and sequences of passes depending on the program, work
budgets, fallback rollbacks, and compilation mode.  For example, local
algebraic rewrites hold for any open library function, whereas interprocedural
constant-argument specialization or dead-argument elimination requires a closed
whole-program entry at \texttt{main}.  To compose arbitrary dynamic edit
sequences without re-proving each schedule, \sys records committed
transformations in an inductive \texttt{EditHistory} list parameterized by the
active startup mode (open-unit entry, zero-argument \texttt{Csem} \texttt{main},
or prepared \texttt{argc}/\texttt{argv} startup;
\S\ref{sec:correctness-chain}).  Starting from baseline revision~0, each
committed \texttt{Proposal} appends an \texttt{EditCorrect} proof certified
compatible with the request's mode.  Whole-optimizer soundness then follows by
induction over \texttt{EditHistory} regardless of which passes fired or rolled
back, while Lean's type system statically prevents closed-world passes from
firing during open library compilation.

\noindent\textbf{Scheduling and deferred-lowering fallback.}
Following Clang~\texttt{-O1}, \sys's scheduler runs four phases: early function
simplification (visits~1--18), bottom-up call-graph SCC inlining and scalar
cleanup (19--62, capped at two-thirds of the remaining work budget so late
passes are not starved), module-level global optimization (63--69), and late
loop/vector passes (70--103).  Each committed edit increments the IR revision,
automatically invalidating stale revision-indexed facts (\S\ref{sec:star-repr}).

Connecting this 103-visit middle-end to a verified backend introduces a
distinctive systems constraint.  Because a certified backend (like CompCert's
translation-validated register allocator~\cite{leroy2009compcert}) can never
silently emit unverified fallback code, it must refuse a transformed function
if an aggressive edit (e.g., heavy inlining or vectorization) exceeds a
verified stack-frame limit, fails an allocation validator, or falls outside
proved target recipes (\S\ref{sec:impl-backend}).  Running full lowering after
every edit would put the backend inside the optimizer's inner loop, whereas
lowering only at the end risks discarding all earlier valid optimizations if
one late edit is refused.  \sys resolves this trade-off in three steps
(Figure~\ref{fig:scheduler}): (1)~\emph{preflight baseline}, lowering baseline
revision~0 once up front to surface genuine errors early and cache a certified
fallback; (2)~\emph{deferred schedule}, accumulating edits (e.g.,
$0 \xrightarrow{a} 1 \xrightarrow{b} 2$) in memory and lowering only the final
revision in the common case; and (3)~\emph{eager retry and restoration},
replaying eagerly per edit only when final lowering refuses so earlier valid
edits (revision~1 after~$a$) are retained while dropping~$b$, or restoring
baseline~0 if needed, guaranteeing that optional optimizations never break
compilation of a valid C program.  Finally, whole-unit scalar projection routes
purely scalar units to CompCert's \emph{Scalar} emitter and packed units to
\sys's \emph{Packed} emitter (\S\ref{sec:impl-backend}).

%-------------------------------------------------------------------------------
\section{Implementation}
\label{sec:impl}
\label{sec:impl-backend}
\label{sec:impl-driver}
%-------------------------------------------------------------------------------

\begin{table*}[!t]
\centering
\caption{\textbf{Development effort by phase.}
Model tokens are in millions, rounded after aggregation. Human prompt tokens
count submitted text separately.}
\label{tab:development-effort}
\smallskip
\small
\setlength{\tabcolsep}{4pt}
\begin{tabular*}{\textwidth}{@{\extracolsep{\fill}}lrrrrrr@{}}
\toprule
& \multicolumn{4}{c}{\textbf{Model tokens (millions)}} &
\multicolumn{2}{c}{\textbf{Human prompts}} \\
\cmidrule(lr){2-5}\cmidrule(l){6-7}
\textbf{Phase} & Uncached in & Cached in & Output & Total & Messages & Tokens \\
\midrule
System design & 24.71 & 374.40 & 3.21 & 402.33 & 104 & 11,178 \\
\ir implementation & 379.13 & 2,980.51 & 6.60 & 3,366.24 & 77 & 3,333 \\
Backend and SIMD & 1,447.06 & 10,650.17 & 22.37 & 12,119.60 & 134 & 10,079 \\
O1 optimization & 959.71 & 13,283.24 & 39.67 & 14,282.62 & 139 & 20,804 \\
\midrule
\textbf{Total} & 2,810.60 & 27,288.33 & 71.85 & 30,170.78 & 454 & 45,394 \\
\bottomrule
\end{tabular*}
\end{table*}

We implement \sys in Lean~4 atop CompCert4Lean~\cite{wang2026compcert4lean},
adding 3,993 files and 717,347 physical lines (excluding \texttt{tests/},
scripts, and build outputs) to its 190-file (397,368-line) baseline for a total
of 4,183 files (1,114,715 lines): 1,460 files (289,797 lines) define \ir, and the rest cover the
103-visit O1 optimizer, packed backend, multi-unit driver, and simulation
proofs.
Following CompCert4Lean, \sys reuses a pinned OCaml CompCert~3.17 frontend for
C preprocessing and elaboration bridged via JSON to the verified Lean core and
assembly printer, isolating per-file elaboration in forked transactions backed
by a persistent Lean daemon.

\noindent\textbf{Packed SIMD lowering, allocation, and scalar projection.}
Stock CompCert assumes scalar registers and stack slots, breaking when 128-bit
\texttt{XMM} vectors coexist with 32- and 64-bit scalar views that can silently
corrupt upper lanes across calls.
\sys lowers \ir directly to assembly 
without re-entering \texttt{CminorSel} or
\texttt{RTLgen}: a verified selector (\texttt{ToPackedRTL}) targets
\emph{physical RTL} spanning scalar and 128-bit SIMD instructions, with
register-pressure-aware addressing-mode folding and validated parallel-copy
lowering for block arguments and ABI marshaling.
A verified packed register-allocation validator enforces alias-unit
disjointness, call clobbers, and 16-byte full-width spills, backed by verified
opcode capability closure.
To retain CompCert's scalar optimizations on ordinary C code,
\texttt{Projected\allowbreak Compiler} projects purely scalar units back onto
CompCert's verified scalar RTL and graph-coloring (IRC) allocator; both paths
satisfy the top-level simulation theorem (\S\ref{sec:correctness-thm}; details
in Appendix~\ref{app:impl-backend}).

\noindent\textbf{Multi-unit AST linking and validated executable binding.}
To enable whole-program optimization across translation units without local atom
collisions, \sys's checked AST linker normalizes participating C files into one
namespace by qualifying \texttt{static} definitions per unit, coalescing
externals, rewriting symbol-plus-offset initializers, and checking
\texttt{-fno-common} storage ownership.
On non-PIC Linux x86-64 direct-executable builds, this lets O1 inline or
specialize non-\texttt{static} functions (such as public \texttt{Swap} in
\texttt{Perm}; Appendix~\ref{app:opt-examples}).
Because \texttt{ld} lies outside Lean's proof model, the driver records O1's
prevailing-definition assumptions, validates them against object digests, the
linker map, and the final ELF symbol table, and falls back to conservative
per-unit bindings on mismatch.

\noindent\textbf{Agentic development statistics.}
Table~\ref{tab:development-effort} breaks down metered Codex token usage and
confirmed human prompts across the four overlapping development phases
(\S\ref{sec:star-design-loop}, \S\ref{sec:delta-refinement}).
Using parallel subagents for pass refinement, proof repair, and corpus replay,
agents consumed 30.17B metered tokens across 101,546 responses (plus 89.51M for
manuscript/admin tasks), with prefix caching supplying 90.66\% of input tokens.
Runs used \texttt{gpt-6-astra}, \texttt{gpt-6.2-astra}, \texttt{gpt-6.2-sol},
and \texttt{gpt-5.6-sol} at \texttt{max} (85.2\%) or \texttt{high} (14.8\%)
reasoning effort.

\noindent\textbf{Human engineering effort.}
As Table~\ref{tab:development-effort} shows, building \sys required only 454
confirmed human prompts (45,394 tokens) across all four phases---a remarkably
small human footprint relative to the ambition of designing a new typed SSA IR,
implementing a verified SIMD backend, and migrating and proving 103 LLVM~O1
pass visits across 717K lines of Lean.
This low intervention count underscores the effectiveness of our corpus-guided
IR design and delta-refinement migration methodology.
Among the 450 classifiable prompts, 53.1\% performed technical review and
auditing, 30.2\% managed workflow dispatch, and 16.7\% supplied direct
technical direction (compared with the 0.3\% reported for
CompCert4Lean~\cite{wang2026compcert4lean}, which ported an existing Rocq
specification).

%-------------------------------------------------------------------------------
\section{Correctness and Trust Boundaries}
\label{sec:correctness}
\label{sec:correctness-thm}
\label{sec:correctness-chain}
\label{sec:correctness-tcb}
%-------------------------------------------------------------------------------

\noindent\textbf{End-to-end backward simulation.}
Following CompCert and CompCert4Lean~\cite{leroy2009compcert,wang2026compcert4lean},
\sys proves end-to-end semantic preservation directly over its pure System~V
Linux x86-64 request dispatcher \texttt{compileRequest} across all three
optimization profiles (\texttt{O0}, \texttt{O1}, and \texttt{O2}).  Whenever a
well-formed JSON compilation request succeeds with
$\mathrm{compileRequest}(q) = \mathrm{ok}(o)$, Lean inverts decoding to recover
the CompCert~C program $P$ (\texttt{Csyntax}), target configuration $c$, and
chosen assembly AST $A$, equating $o$ to the exact serialized encoding of $A$
(covering both packed SIMD emission and scalar-projected CompCert assembly), and
proves, for every external-call model $E$ satisfying the memory-helper contract,
{\small\[
  \mathrm{backward\_simulation}
  \bigl(\mathrm{Csem}(E, P),\,\mathrm{PackedAsm}(c, E, A)\bigr).
\]}%
For every defined execution of $P$, every observable behavior of $A$ (exit
status, divergence, and ordered trace of external events) is therefore a
permissible behavior of $P$, and any observable trace prefix before C undefined
behavior is preserved.  A companion theorem (\texttt{ReturnsOnly}) ensures
effectful diagnostic stage capture does not alter pure compilation outputs.

\noindent\textbf{Per-pass simulation chain and entry scope.}
The top-level backward simulation composes three verified stages (converting
forward simulations via target determinacy and source
receptiveness~\cite{leroy2009compcert}): (1)~CompCert4Lean's frontend from
\texttt{Csyntax} to \texttt{Cminor} followed by statement flattening and
certificate-checked SSA construction into \ir (\S\ref{sec:star-repr});
(2)~induction over the committed \texttt{EditHistory} (\S\ref{sec:opt-interface}),
preserving suspended call continuations and supplying well-founded decreasing
ranks whenever an edit collapses silent steps; and (3)~\texttt{ToPackedRTL}
lowering into either the alias-checked packed emitter or the scalar-projected
CompCert RTL pipeline (\S\ref{sec:impl-backend}).  Because standard
\texttt{Csem} invokes zero-argument \texttt{main()}, \sys proves a dedicated
\ir-to-assembly simulation for prepared \texttt{argc}/\texttt{argv} startup,
proves checked multi-unit AST linking in a normalized global namespace
(\S\ref{sec:impl-driver}), and constructs a concrete reference provider in Lean
witnessing non-vacuity of the \texttt{memcpy}/\texttt{memmove}/\texttt{memset}
external-call contract.  Readers interested in detailed per-pass proof
obligations and the route-by-route guarantee matrix can refer to
Appendix~\ref{app:correctness}.

\noindent\textbf{Kernel audit and Trusted Computing Base (TCB).}
CI elaborates \sys's public theorem roots with warnings as errors and audits
all transitive dependencies in the Lean~4 kernel (\S\ref{sec:eval-cost-gen}):
the entire proof depends solely on Lean's three standard foundational
axioms (\texttt{propext}, \texttt{Classical.\allowbreak choice}, and
\texttt{Quot.sound}), with zero \texttt{sorry}s or custom axioms.  As in
CompCert4Lean~\cite{wang2026compcert4lean}, deploying a compiled binary trusts
the Lean~4 kernel and runtime, the pinned OCaml CompCert~3.17 preprocessor and
elaborator with its JSON bridge, CompCert's assembly printer, the host
assembler and linker (guarded by operational linker-map and ELF symbol checks
for direct-executable bindings), \texttt{libc}, OS startup, and hardware.
Offline AI coding agents, reference LLVM traces, and the unverified
experimental LLVM-to-\ir converter used only for Route~\texttt{I} evaluation
(\S\ref{sec:eval-setup}; never invoked on C inputs) sit strictly outside the
TCB.

%-------------------------------------------------------------------------------
\section{Evaluation}
\label{sec:eval}
%-------------------------------------------------------------------------------

\subsection{Experimental Setup}
\label{sec:eval-setup}

\begin{table*}[!t]
\centering
\caption{\textbf{Direct-executable x86-64 runtime ratios on the 209
source-comparable workloads.}
C compiles C with \sys \texttt{-O1}; I and L lower the same LLVM~O1 module with
\sys and \texttt{llc}. Each workload contributes one ratio of median runtimes. A
ratio below 1 means the numerator ran faster.}
\label{tab:runtime-ratios}
\smallskip
\small
\setlength{\tabcolsep}{4pt}
\begin{tabular*}{\textwidth}{@{\extracolsep{\fill}}lrrrrr@{}}
\toprule
& \multicolumn{3}{c}{\textbf{End-to-end vs.\ Clang \texttt{-O1}}} &
\multicolumn{2}{c}{\textbf{Gap decomposition}} \\
\cmidrule(lr){2-4}\cmidrule(l){5-6}
\textbf{Metric} & \textbf{\sys (Ours) / Clang \texttt{-O1}} &
CompCert / Clang \texttt{-O1} & CompCert4Lean / Clang \texttt{-O1} &
I/L (Backend) & C/I (Middle-end) \\
\midrule
Geomean & \textbf{1.105} & 1.746 & 1.642 & 1.117 & 0.989 \\
Median  & \textbf{1.084} & 1.400 & 1.312 & 1.064 & 1.015 \\
P90     & \textbf{1.358} & 2.800 & 2.572 & 1.393 & 1.177 \\
\bottomrule
\end{tabular*}
\end{table*}

\begin{table*}[!t]
\centering
\caption{\textbf{End-to-end x86-64 runtime ratios on six SPEC CPU~2026 workloads.}
Each ratio divides the compiler's elapsed time by Clang~20.1.0 \texttt{-O1}
time on the same input. A ratio below 1 favors the compiler in the column.}
\label{tab:spec-runtime}
\smallskip
\small
\setlength{\tabcolsep}{4pt}
\begin{tabular*}{\textwidth}{@{\extracolsep{\fill}}lrrrrrrr@{}}
\toprule
& & \multicolumn{3}{c}{\textbf{Test}} & \multicolumn{3}{c}{\textbf{Train}} \\
\cmidrule(lr){3-5}\cmidrule(l){6-8}
\textbf{Workload} & \textbf{LoC} & \sys & CompCert & CompCert4Lean & \sys &
CompCert & CompCert4Lean \\
\midrule
LBM     &   1,016 & 1.041 & 1.478 & 1.499 & 0.989 & 1.600 & 1.638 \\
Neutron &   3,832 & 1.163 & 2.335 & 2.305 & 1.155 & 1.868 & 1.855 \\
TeaLeaf &   4,284 & 1.120 & 1.251 & 1.246 & 0.921 & 1.153 & 1.162 \\
NAB     &  17,776 & 1.232 & 1.259 & 1.268 & 1.230 & 1.251 & 1.265 \\
Zstd    &  34,920 & 1.261 & 1.554 & 1.569 & 1.416 & 1.989 & 2.012 \\
SQLite  & 232,586 & 1.221 & 1.197 & 1.172 & 1.129 & 1.197 & 1.203 \\
\midrule
Geomean &         & 1.171 & 1.471 & 1.469 & 1.129 & 1.474 & 1.487 \\
\bottomrule
\end{tabular*}
\end{table*}

\noindent\textbf{Workloads.}
We draw our primary benchmarks from the performance workloads in
\texttt{llvm-test-suite}~\cite{llvmtestsuite} and CompCert's
\texttt{small-tests}~\cite{compcertmanual}.
Extracting all C programs compatible with CompCert~C yields a 210-workload
corpus (181 from \texttt{llvm-test-suite} and 29 from CompCert) spanning 807
translation units and 221 execution recipes.
Offline IR design (\S\ref{sec:star-design-loop}) used only the 29 CompCert
programs, and delta refinement (\S\ref{sec:delta-refinement}) used this
210-workload corpus.
Runtime ratios evaluate \textbf{209 source-comparable workloads}, excluding
\texttt{revertBits}, whose feature-test macro takes a trivial return path under
CompCert's frontend while running two loops under Clang.

To evaluate generalization, we also benchmark all six pure-C
workloads from SPEC CPU~2026~\cite{speccpu2026} compatible with CompCert~C,
strictly held out from the IR design.

\noindent\textbf{Four-way comparison (C, G, I, L) and baselines.}
All x86-64 experiments run on Linux on an Intel Core i5-14500 with pinned
LLVM~20.1.0.
To separate middle-end optimization quality from backend code generation, we
build each workload four ways:
\textbf{(C)}~verified \sys \texttt{-O1} from original C;
\textbf{(G)}~Clang~20.1.0 \texttt{-O1} from original C;
\textbf{(I)}~the frozen LLVM~O1 module converted to \ir by our
operation-preserving importer and lowered by \sys's backend; and
\textbf{(L)}~\texttt{llc -O1} lowering that same frozen LLVM~O1 module.
Thus \texttt{C/G} measures end-to-end runtime against Clang, \texttt{I/L}
isolates backend code-generation overhead on identical LLVM-optimized IR, and
\texttt{C/I} isolates middle-end optimization parity with \sys's backend held
fixed.
All compilers build direct executables; we compare against stock CompCert~3.17
and CompCert4Lean (invoked at \texttt{-O2}, which matches \texttt{-O1} in each).

\noindent\textbf{Measurement protocol.}
For each workload, all four binaries run pinned to the same logical CPU core
across four position-balanced rounds, with each run checking the workload's
original oracle outside the timed interval.
Each workload contributes one ratio of per-route median wall-clock times (below
$1$ favors the numerator), summarized by equal-weight geometric mean, median,
and nearest-rank 90th percentile (P90).

\subsection{End-to-End Performance and Gap Decomposition}
\label{sec:eval-perf}

\noindent\textbf{End-to-end speedup over certified baselines.}
Across the 209 source-comparable workloads (Table~\ref{tab:runtime-ratios}),
\sys \texttt{-O1} achieves an end-to-end geometric mean of $1.105\times$
Clang~20.1.0 \texttt{-O1}, substantially outperforming both CompCert4Lean
($1.642\times$) and stock CompCert~3.17 ($1.746\times$).
Improvements hold across the distribution, cutting median runtime from
$1.312\times$/$1.400\times$ to $1.084\times$ and P90 tail slowdown from
$2.572\times$/$2.800\times$ down to $1.358\times$.

\noindent\textbf{Decomposing the gap: middle-end parity vs.\ backend cost.}
Table~\ref{tab:runtime-ratios} pinpoints the source of the remaining gap to
Clang.
Isolating backend code generation on identical frozen LLVM~O1 modules yields
\texttt{I/L} $= 1.117\times$ geomean (P90 $1.393\times$), closely tracking
\sys's $1.105\times$ end-to-end ratio (P90 $1.358\times$).
Holding \sys's backend fixed and comparing native \sys \texttt{-O1} against
imported LLVM~O1 IR yields \texttt{C/I} $= 0.989\times$ geomean (median
$1.015\times$, P90 $1.177\times$).
Thus \sys achieves near parity with LLVM~O1's middle-end optimizations, and the
remaining slowdown against Clang stems primarily from backend code generation.

\begin{table*}[!t]
\centering
\caption{\textbf{Controlled rewrite experiments.}
Before and After report median runtimes~(s) for native \sys
\texttt{-O1} before and after enabling the listed verified rewrite pass;
Speedup is Before~/~After.}
\label{tab:rewrite-ablations}
\smallskip
\small
\setlength{\tabcolsep}{4pt}
\begin{tabularx}{\textwidth}{@{}>{\raggedright\arraybackslash}p{.14\textwidth}
  >{\raggedright\arraybackslash}X rrr@{}}
\toprule
\textbf{Workload} & \textbf{Change in the IR} &
\textbf{Before (s)} & \textbf{After (s)} & \textbf{Speedup} \\
\midrule
\texttt{netbench-url} &
Fold signed byte load and cast; both \texttt{movsbl} in \texttt{boyer\_moore}
become memory-operand \texttt{movzbl}. &
3.193 & 2.860 & $1.12\times$ \\
TSVC Recurrences &
Reserve budget for loop rotation and load elimination; inner loops
\texttt{s321}/\texttt{s322}/\texttt{s323} each lose one load. &
5.479 & 2.357 & $2.32\times$ \\
Whetstone &
Peel Module~8's first taken iteration; two global loads, five FP ops, and a
stack store leave the steady loop. &
1.225 & 1.041 & $1.18\times$ \\
Himeno &
Keep descriptor offsets folded into memory operands; stack references in
\texttt{jacobi} drop from 219 to 152. &
1.138 & 1.078 & $1.06\times$ \\
\bottomrule
\end{tabularx}
\end{table*}

\noindent\textbf{Generalization on SPEC CPU~2026.}
To test generalization beyond the 210-workload corpus,
Table~\ref{tab:spec-runtime} evaluates six pure-C SPEC CPU~2026 workloads
(1,016--232,586~LoC, supported by CompCert's frontend) against Clang~20.1.0 \texttt{-O1}.
\sys averages $1.171\times$ (Test) and $1.129\times$ (Train), closely tracking
the $1.117\times$ backend overhead while beating CompCert~3.17
($1.471\times$/$1.474\times$) and CompCert4Lean ($1.469\times$/$1.487\times$).
Notably, \sys cuts Neutron Test from $2.335\times$/$2.305\times$ to
$1.163\times$ (and Train to $1.155\times$), beats Clang on TeaLeaf
($0.921\times$) and LBM ($0.989\times$) Train, and beats both certified
baselines on all six Train workloads (with Zstd slowest across all three at
$1.416\times$ vs.\ $1.989\times$/$2.012\times$).

\noindent\textbf{Diagnosing remaining outliers.}
The upper tail of Table~\ref{tab:runtime-ratios} highlights clear next steps.
On the middle-end side (\texttt{C/I} P90 $1.177\times$), \texttt{Himeno},
\texttt{matmul\_f64\_4x4}, and \texttt{Whetstone} are limited by unproved
pointer-disjointness and alias-separation obligations (blocking descriptor-load
hoisting or staging result writes across inner loops), register pressure, and
cross-iteration floating-point forwarding.
On the backend side (\texttt{I/L} P90 $1.393\times$), \texttt{Floyd--Warshall}
and \texttt{MAFFT} dominate due to register allocation, scheduling, and
block-layout overhead.

\subsection{Certified Rewrites, IR Alignment, and Pass Coverage}
\label{sec:eval-rewrites}

\noindent\textbf{Per-pass ablation of verified rewrites.}
Aggregate speedups alone do not show whether individual middle-end passes
survive lowering to x86-64 assembly without being undone by instruction
selection or register allocation.
To verify that delta-refined \ir passes directly drive end-to-end gains,
Table~\ref{tab:rewrite-ablations} isolates four representative verified
transformations---narrow-load folding (\texttt{netbench-\allowbreak url},
\S\ref{sec:walkthrough}), loop rotation and load elimination (TSVC Recurrences,
Appendix~\ref{app:opt-examples}), loop peeling (Whetstone), and addressing-mode
retention (Himeno)---comparing native \sys \texttt{-O1} before and after
enabling each pass.
In every case, the intended IR/assembly simplification persists through the
backend and yields a $1.06\times$ to $2.32\times$ whole-program speedup.

\noindent\textbf{IR structural alignment and O1 pass coverage.}
Two corpus-wide metrics quantify alignment with LLVM~O1.
First, our operation-preserving importer (which converts LLVM IR to \ir) reproduces all 210 frozen LLVM~O1 modules (24,359
entities and 647,064 LLVM instructions, including cold definitions) with
identical IR digests, and both \sys and \texttt{llc} pass all 221 execution
recipes.
Second, 
% normalizing away arbitrary SSA value IDs and block order across 5,270
% unambiguously paired functions in direct-executable captures finds 415
% identical normalized reachable typed IRs, 1,059 equal reachable CFGs, and 1,332
% equal decision graphs.
across Clang~20.1.0's 103-visit / 71-pass O1 pipeline
(\S\ref{sec:delta-refinement}), \sys populates all 71 pass names with 31
default verified rewrite proposals, 4 request-gated rewrites, 6 option-extended
passes, 15 analysis/scheduling/reporting passes, and 15 verified identities for
passes inert on C (such as coroutine or instrumentation hooks).

\subsection{Verification Checks, Compilation Cost, and Generalization}
\label{sec:eval-cost-gen}

\noindent\textbf{Formal verification audit and functional coverage.}
Every CI build compiles Lean, instantiates \sys's request-level
backward-simulation theorem roots, and transitively audits their axiom
footprint, confirming dependence solely on Lean's three standard axioms with
zero \texttt{sorry}s or custom axioms (\S\ref{sec:correctness}).
Functionally, both the Lean compiler and reference pipelines pass all 139
applicable CompCert \texttt{small-tests} at \texttt{O0}--\texttt{O2} with zero
failures or timeouts (excluding 9 non-x86, frontend-only, Rocq-export,
mixed-struct ABI, or wild-pointer upstream cases), plus refusal tests for
malformed requests, unsupported recipes, and out-of-budget fallback.

\begin{table}[!t]
\centering
\caption{\textbf{x86-64 compilation cost and code size.}
Geometric-mean build time (4-core compiling executable) and linked
\texttt{.text} size relative to Clang~20.1.0 \texttt{-O1} across 210
workloads.}
\label{tab:cost-targets}
\smallskip
\footnotesize
\setlength{\tabcolsep}{3pt}
\begin{tabular*}{\columnwidth}{@{\extracolsep{\fill}}lrr@{}}
\toprule
\textbf{Compiler} & \textbf{Build time} & \textbf{Linked \texttt{.text} size} \\
\midrule
\sys          & $11.63\times$ & $1.392\times$ \\
CompCert~3.17 & $1.15\times$  & $1.022\times$ \\
CompCert4Lean & $1.99\times$  & $1.023\times$ \\
\bottomrule
\end{tabular*}
\end{table}

\noindent\textbf{Compilation cost and code size.}
Across the 210 x86-64 workloads (807 translation units), we compare four-core
compilation executable time against Clang~20.1.0
\texttt{-O1} under per-workload bounds of 300\,s and $100\times$ Clang
(Table~\ref{tab:cost-targets}).
All workloads meet both bounds and pass all 221 execution recipes, averaging
$11.63\times$ Clang, compared with $1.15\times$ for
CompCert~3.17 and $1.99\times$ for CompCert4Lean.
Across the same corpus, \sys's linked \texttt{.text} size averages
$1.392\times$ Clang~\texttt{-O1} (vs.\ $1.022\times$ for CompCert~3.17 and
$1.023\times$ for CompCert4Lean), reflecting extra register copies, stack
spills, and conservative block layout.

\noindent\textbf{Generalization to Apple Silicon (AArch64/NEON).}
To test portability beyond x86-64, \sys also targets macOS on Apple Silicon
(ARM64), pairing an Apple-configured CompCert frontend and Clang Mach-O
toolchain with a verified AArch64/NEON selector and emitter.
Handwritten \ir modules mix
scalar and 128-bit NEON vector functions with full 128-bit \texttt{Q}-register
spill preservation across calls and verified narrow-argument wrappers for
Apple's ARM64 stack ABI.
Evaluated on an Apple M2~Max against frozen Apple LLVM controls
(Table~\ref{tab:arm64}), \sys reaches a $1.128\times$ geometric-mean runtime
across 28 handwritten \ir modules, demonstrating that \ir's semantics and
capability-checked lowering extend cleanly beyond x86-64.

\begin{table}[!t]
\centering
\caption{\textbf{Apple M2~Max (AArch64/NEON).}
28 handwritten \ir modules vs.\ frozen Apple LLVM controls.}
\label{tab:arm64}
\smallskip
\footnotesize
\setlength{\tabcolsep}{3pt}
\begin{tabular*}{\columnwidth}{@{\extracolsep{\fill}}lr@{}}
\toprule
\textbf{Metric} & \textbf{Result} \\
\midrule
Handwritten \ir modules & 28 \\
% Whole-program checks passed & 149 \\
% Supplemental invocations passed & 121 \\
Runtime geomean (\sys{} / Apple LLVM) & $1.128\times$ \\
% Modules within $1.20\times$ runtime & 21/28 \\
% Modules exceeding $1.5\times$ Mach-O size & 22/28 \\
\bottomrule
\end{tabular*}
\end{table}

\subsection{Limitations}
\label{sec:eval-limitations}

\noindent\textbf{Compilation speed.}
Compiling C programs with \sys remains slower than unverified
compilers.
This overhead stems primarily from running verified passes and certificate
checks in Lean, alongside conservative data structures
in the optimizer and lowering stages.
Reducing checker overhead and optimizing Lean runtime data structures remain
important engineering priorities.

\noindent\textbf{Optimization scope (\texttt{-O1}).}
Our delta-refinement pipeline currently targets LLVM's \texttt{-O1} passes
within CompCert's C subset.
Extending certified migration to \texttt{-O2} passes (such as
loop auto-vectorization, interprocedural alias analysis, and speculative loop
transformations) requires richer verified pointer-disjointness invariants and
cost models, which we leave to future work.

%-------------------------------------------------------------------------------
\section{Related Work}
\label{sec:related}
%-------------------------------------------------------------------------------

\noindent\textbf{Certified compilers, verified SSA, and low-level code generation.}
CompCert~\cite{leroy2009compcert,leroy2012memory} established end-to-end
backward-simulation verification for C, and
CompCert4Lean~\cite{wang2026compcert4lean} ported it to Lean~4.
Prior SSA extensions, including CompCertSSA~\cite{barthe2014compcertssa} and
verified RTL global CSE/LICM~\cite{monniaux2021licm}, operate \emph{after}
\texttt{CminorSel}, where target lowering obscures source structure.
\sys places \ir before instruction selection while bridging \texttt{ccval}
evaluators to precise scalar/SIMD ops, complementing CompCert pointer-cast~\cite{kang2015intptrcast}
and separate-compilation~\cite{kang2016sepcompcert} work with addressed
placement commutation (\S\ref{sec:star-repr}) and ELF-validated multi-unit
linking (\S\ref{sec:impl-driver}).
Outside C, Pancake~\cite{zhao2025pancake} compiles a driver language via CakeML,
Jitk~\cite{wang2014jitk} targets \texttt{Cminor} for in-kernel filters,
Serval~\cite{nelson2019serval} and Jitterbug~\cite{nelson2020jitterbug} verify
BPF JITs with ABI and register-state proofs (echoing our 128-bit
\texttt{XMM}/\texttt{Q} spills), and
Velosiraptor~\cite{achermann2025velosiraptor} synthesizes verified OS
memory-translation code offline outside its TCB.

\noindent\textbf{LLVM formalization, translation validation, and binary checking.}
Vellvm~\cite{zhao2012vellvm} formalizes LLVM SSA semantics,
Alive2~\cite{lopes2021alive2} performs bounded SMT translation validation under
\texttt{poison}/UB rules, and Crellvm~\cite{kang2018crellvm} checks per-run
Coq witnesses for instrumented LLVM passes.
For binaries, Sewell et al.~\cite{sewell2013sel4tv} validate
\texttt{gcc -O1/-O2} seL4~\cite{klein2009sel4} builds,
VeriWasm~\cite{johnson2021veriwasm} validates Cranelift SFI,
OCOLOS~\cite{zhang2022ocolos} optimizes live binary code layout, and clashes
between eBPF verifiers like PREVAIL~\cite{gershuni2019prevail} and optimizing
compilers motivate post-verification merging~\cite{kuo2022party} or
language/runtime alternatives~\cite{dwivedi2024fast,jia2025rex}.
Proving reusable passes once inside a competitive \texttt{-O1} C compiler
avoids both per-run LLVM validation and brittle binary decompilation.

\noindent\textbf{Optimization discovery, compiler testing, and agentic proof synthesis.}
Differential DCE testing~\cite{theodoridis2022dce} exposes missed GCC/LLVM
optimizations, while LLM fuzzers (Fuzz4All~\cite{xia2024fuzz4all},
WhiteFox~\cite{yang2024whitefox}) and compilation-inconsistency
analyses~\cite{chen2026backdoor} uncover optimizer bugs, motivating mechanized
proofs.
TASO~\cite{jia2019taso} decouples legality from cost models for verified tensor
rewrites, which \sys extends to imperative CFGs with block memory and
observable traces.
Recent agentic and spec-driven workflows automate optimization and verification:
LPO~\cite{xu2025lpo} discovers LLVM peepholes, Trivet~\cite{liao2026trivet}
automates Lean LLVM translation-validation proofs, Ave~\cite{mai2026ave} guides
GPU optimization with data-flow invariants,
AutoVerus~\cite{yang2025autoverus} automates Rust proof synthesis, and
SpecFS~\cite{liu2026specfs} generates a concurrent file system from structured specs.
\sys applies this offline feedback loop to author deterministic Lean compiler
passes with zero runtime LLM or LLVM dependency (\S\ref{sec:star-design-loop},
\S\ref{sec:delta-refinement}).

\noindent\textbf{High-performance verified systems.}
Verified systems show that performance and tractable proofs require co-designing
intermediate abstractions: FSCQ~\cite{chen2015fscq}, DFSCQ~\cite{chen2017dfscq},
Perennial~\cite{chajed2019perennial}, AtomFS~\cite{zou2019atomfs},
DaisyNFS~\cite{chajed2022daisynfs}, and RefFS~\cite{zou2024reffs} structure
crash-safety and concurrency specs so fast file systems remain provable, while
Sift~\cite{ma2022sift}, Verus~\cite{lattuada2024verus},
Anvil~\cite{sun2024anvil}, and RedLeaf~\cite{narayanan2020redleaf} target
verified or Rust-isolated systems (trusting unverified compilers).
For verified C systems such as seL4~\cite{klein2009sel4},
SeKVM~\cite{li2021sekvm}, and Spoq~\cite{li2023spoq}, source guarantees hold at
runtime only if compilation preserves semantics; \ir brings this co-design into
the certified C compiler itself.

%-------------------------------------------------------------------------------
\section{Conclusion}
\label{sec:conclusion}
%-------------------------------------------------------------------------------

The historic performance gap of certified C compilers is not an inherent price
of verification, but stems from post-selection optimization placement and
proof-engineering scale.  By placing \ir (a block-argument typed SSA IR
bridging inherited CompCert evaluators and precise scalar/SIMD operations)
before instruction selection, shaping it across 13 corpus-guided revisions, and
migrating Clang~20.1.0's 103-visit O1 schedule via offline agentic delta
refinement, \sys keeps AI agents and LLVM traces outside the TCB while
delivering a machine-checked C-to-assembly backward simulation in Lean.  Across
209 source-comparable C workloads on Linux x86-64, \sys \texttt{-O1} reaches
$1.105\times$ Clang~20.1.0 \texttt{-O1} geomean runtime (beating CompCert~3.17
at $1.746\times$ and CompCert4Lean at $1.642\times$), achieves
$1.171\times$/$1.129\times$ on six SPEC CPU~2026 workloads, and reaches
$0.989\times$ imported LLVM~O1 IR on the same backend---showing that
verification-friendly abstractions paired with offline agentic refinement make
high-performance certified systems software practical.

%-------------------------------------------------------------------------------
\bibliographystyle{plain}
\bibliography{references}

\ifdefined\NOAPPENDIX
\appendix
\refstepcounter{section}\label{app:star-revisions}
\refstepcounter{section}\label{app:opt-examples}
\refstepcounter{section}\label{app:impl-backend}
\refstepcounter{section}\label{app:correctness}
\else
\clearpage
\onecolumn
\appendix
%-------------------------------------------------------------------------------
\section{\ir Specification Revisions from Corpus Review}
\label{app:star-revisions}
%-------------------------------------------------------------------------------

Before freezing \ir for compiler implementation, we evolved the IR
specification across 13 revisions (v1--v13) against CompCert's 29-program
\texttt{small-tests} performance corpus (101 unique C source files).
Table~\ref{tab:star-revisions} summarizes the five major specification shifts
surfaced by the two-track agentic corpus review (\S\ref{sec:star-design-loop}).
Each row records the revision range, which track surfaced the gap (Track~A:
\texttt{Cminor}-to-RTL integration and compatibility; Track~B: expressiveness
and backend retention of \texttt{clang -O2} optimizations), the concrete
benchmark evidence, and the resulting \ir mechanism consolidated by v13.

\begin{table}[h]
\centering
\caption{\textbf{\ir specification changes from the corpus review.}
Track~A checks compatibility from \texttt{Cminor} to RTL. Track~B checks which
\texttt{clang -O2} computations \ir can express and retain through lowering.}
\label{tab:star-revisions}
\smallskip
\small
\setlength{\tabcolsep}{5pt}
\begin{tabularx}{\textwidth}{@{}>{\raggedright\arraybackslash}p{.16\textwidth}
  c >{\raggedright\arraybackslash}p{.34\textwidth}
  >{\raggedright\arraybackslash}X@{}}
\toprule
\textbf{Revision and gap} & \textbf{Track} & \textbf{Review evidence} &
\textbf{Resulting \ir mechanism} \\
\midrule
\textbf{v1--v2}\newline SIMD retention & B &
Clang emits ten packed double multiplies (\texttt{mulpd}) in \texttt{nbody}'s
\texttt{setup\_bodies}. Scalarization can turn each into two scalar multiplies. &
Check target support for the selected operations and full-width spills for
vectors live across calls. To claim native SIMD, check that packed arithmetic
survives allocation and reaches the final code. \\
\addlinespace
\textbf{v3--v4}\newline Three-way comparison & B &
Six Clang O2 calls in \texttt{qsort} and SPASS use three-way comparisons.
A two-test expansion can observe an LLVM \texttt{undef} operand twice. &
The v4 rules for \texttt{scmp} and \texttt{ucmp} observe each operand once
and return $-1$, $0$, or $1$ according to signed or unsigned order. \\
\addlinespace
\textbf{v10--v11}\newline Value carriers & A, B &
In the baseline \texttt{fib} \ir function, the \texttt{argv[1]} pointer and the
integer sum both have type \texttt{ccval}. &
The checked identity route covers all 73 scalar \texttt{Cminor} operations.
Keep pointer operations compatible. Use \texttt{unpack} for proven numeric
operands and \texttt{pack} to return results across the boundary. \\
\addlinespace
\textbf{v11--v13}\newline Source layout & A, B &
In the raytracer's \texttt{vlength2}, two double fields reach \texttt{Cminor}
as byte offsets 0 and 8. Fusing the loads requires a valid 16-byte span. &
Carry field layout through \texttt{Csharpminor} into frame intervals. Tie
facts to an IR revision and program point. After an edit, transport their
proofs or discard the facts. \\
\addlinespace
\textbf{v13}\newline Partial division & A, B &
\texttt{fft} contains signed division by two. In the review's boundary case,
the old rule let an unknown dividend produce an unknown quotient. &
Precise integer division and remainder require known operands. Even with a
nonzero divisor, $U_{32}/2$ has no transition to the next instruction. \\
\bottomrule
\end{tabularx}
\end{table}

%-------------------------------------------------------------------------------
\section{Worked Examples Across Optimization Scopes}
\label{app:opt-examples}
%-------------------------------------------------------------------------------

To show how delta refinement and proof-bearing composition operate across
increasing program scopes, we examine three representative certified
optimizations from our corpus (ablated quantitatively in
\S\ref{sec:eval-rewrites}).

\noindent\textbf{Intra-block value and memory folding.}
In \S\ref{sec:walkthrough}, we traced how folding adjacent signed loads and
zero-extensions (\texttt{s = load.s8 p; t = cast.u8 s} $\to$
\texttt{t = load.u8 p}) eliminates two \texttt{movsbl} instructions in
\texttt{netbench-url} (3.19\,s $\to$ 2.86\,s).  At the proof level, \sys
decomposes this optimization across two O1 visits---\texttt{instcombine}
(visit~53) and aggressive dead-code elimination (\texttt{adce}, visit~55)---for
widths $w \in \{8,16\}$.  Rather than deleting \texttt{load.s8} immediately,
visit~53 checks single use and adjacency (guaranteeing identical memory~$m$)
and rewrites the second row (\texttt{cast.u8}) into \texttt{load.u8 p}, lifting
a bitwise sign/zero-extension lemma through CompCert's byte-cell decoder.
Keeping \texttt{load.s8} in place at visit~53 makes the local simulation
trivial: whenever \texttt{load.s8} succeeds, \texttt{load.u8} reads the exact
same accessible cells, and whenever \texttt{load.s8} fails, execution has
already halted at the original row.  Visit~55 (\texttt{adce}) then erases the
now-unused \texttt{load.s8}: while deleting an arbitrary dead load is unsound
in CompCert (because a failing load must not become a no-op), the immediately
following \texttt{load.u8 p} enforces identical alignment and read-permission
checks, preserving failure behavior.  Regression tests verify acceptance at 8-
and 16-bit widths and rejection under width mismatch, an intervening store, an
intervening call, or an extra use of~\texttt{s}.

Non-adjacent intra-block memory passes generalize this pattern with explicit
non-aliasing or representation proofs.  In \texttt{Whetstone}'s \texttt{P0},
\texttt{early-cse} (visit~27) eliminates redundant scalar reloads separated by
variable-index array stores by proving that distinct global symbols map to
distinct memory blocks (\texttt{Mem.load\_\allowbreak store\_\allowbreak other}).  In the
\texttt{arcode} arithmetic coder, forwarding a stored halfword across
non-clobbering instructions to a narrow reload inserts an explicit compatible
truncation/sign-extension cast rather than a raw move, preserving the bits
discarded by \texttt{Mem.storev}.

\noindent\textbf{Multi-block loop rotation and memory recurrences.}
Higher-scope loop passes must reason simultaneously about CFG restructuring,
block-argument tuples, memory aliasing, and termination.  Consider
\texttt{loop-rotate} (visit~74) followed by \texttt{loop-load-elim} (visit~80)
on \texttt{TSVC Recurrences}.  Given a pretested loop with header $H(i,s)$,
body~$B$, exit~$X$, and a latch computing $(i',s')$ before jumping back to
$H(i',s')$, rotation leaves an initial zero-trip guard at~$H$ and clones the
header test into the latch.  A purely structural SSA checker would accept a
buggy clone that tests or forwards $H$'s old parameters $(i,s)$ instead of
substituting the freshly computed latch tuple $(i',s')$ into both the cloned
branch condition and its outgoing body/exit edges.  Moreover, folding the old
latch jump into the cloned test removes a silent execution step: \sys's
simulation proof supplies a well-founded decreasing rank (preventing collapsed
steps from masking silent divergence) and extends the state relation across
calls suspended immediately before the latch jump.

Exposing this rotated latch unlocks visit~80 (\texttt{loop-load-elim}), which
forwards the prior iteration's array store across the backedge into a loop
block argument.  During corpus replay on \texttt{TSVC Recurrences}, delta
refinement revealed an interaction bug: enabling direct-executable callee
bindings caused early SCC visits to consume the module's work budget before
visits~74 and~80 could run.  Indexing predecessor lookups in the loop matcher
and enforcing the two-thirds SCC budget cap restored both late passes, cutting
inner-loop loads across the three hot recurrence kernels from $(3,5,4)$ to
$(2,4,3)$ and reducing median runtime from 5.48\,s to 2.36\,s---matching the
2.35\,s imported LLVM~O1 control.  A related multi-block pass in
\texttt{Whetstone} Module~8 peels the first iteration of an invariant loop
store so its initial permission check and write occur in order before
eliminating repeated stores on subsequent iterations (1.23\,s $\to$ 1.04\,s).

\noindent\textbf{Interprocedural inlining, logical frames, and symbol binding.}
At the call-graph level, verified C inlining (\texttt{inline}, visit~24) must
reconcile CFG splicing with CompCert's block-allocation semantics.  Even when a
callee's local variables fit inside the caller's stack frame, \sys cannot
simply pretend the callee's frame never existed: in CompCert, every function
entry allocates a fresh memory block (advancing \texttt{Mem.nextblock}), and a
pointer to an inlined local passed to an external observer must remain disjoint
from caller variables and lose permissions once the inlined body returns.
\sys therefore splices the callee with explicit logical frame enter/leave
scopes backed by 16-byte-aligned disjoint intervals in the caller's physical
frame.  Proving the splice against logical allocate/free semantics first is
essential for soundness: reusing dirty stack bytes without a refinement proof
could replace an uninitialized unknown $U_{32}$ with leftover concrete zero
bits, breaking non-monotone precise operations (for instance,
$\mathrm{shl}(U_{32},32)$ steps to $U_{32}$, whereas $\mathrm{shl}(0_{32},32)$
has no step).

Interprocedural passes also depend on symbol-resolution guarantees.  When
emitting a standalone assembly file (\texttt{-S}), a call to a non-\texttt{static}
C function cannot be inlined without risking ELF symbol interposition at link
time.  In direct-executable non-PIC builds, \sys records prevailing-definition
assumptions during O1 and validates them against the linker map and final ELF
symbol table before publishing the binary, falling back to translation-unit
bindings on mismatch (\S\ref{sec:impl-driver}).  On \texttt{Perm}, unlocking
verified inlining of public \texttt{Swap} under direct-executable binding drops
\sys's runtime ratio relative to imported LLVM~O1 from $2.034\times$ to
$1.001\times$.

%-------------------------------------------------------------------------------
\section{Backend Lowering, Packed Allocation, and Scalar Projection}
\label{app:impl-backend}
%-------------------------------------------------------------------------------

Once \ir construction or the O1 scheduler selects a certified \ir IR, \sys
lowers it directly to target assembly without re-entering CompCert's
\texttt{CminorSel} or \texttt{RTLgen} stages.  On Linux x86-64, the driver
exposes three optimization profiles that share this verified backend:
\texttt{-O0} lowers baseline \ir IR directly; \texttt{-O1} and \texttt{-O2} run the
103-visit middle-end schedule (\S\ref{sec:opt}) followed by typed integer
selection and optimized backend lowering.  For example, unsigned 64-bit division with a
variable divisor emits an unconditional \texttt{divq} at \texttt{-O0}, whereas
the \texttt{-O1} typed selector emits a runtime
32-bit range guard that dispatches common 32-bit operands to faster
\texttt{divl} execution and falls back to \texttt{divq} otherwise.

\noindent\textbf{Instruction selection and register-pressure retention.}
Both compatible (\texttt{ccval}) and precise typed \ir rows lower through a
single verified selector, \texttt{ToPackedRTL}, into \emph{physical RTL}---an
extended RTL over virtual registers whose instruction set includes both scalar
target operators and 128-bit packed SIMD operations (\texttt{i32x4} and packed
floating-point).  On x86-64, \texttt{ToPackedRTL} selects immediate rotates,
scaled \texttt{base + index*scale + disp} addressing modes, and SSE2 vector
recipes.

Folding multiple \ir rows into a single target instruction requires balancing
local expression compaction against register pressure and machine-word edge
cases.  Before folding an intermediate definition (such as an offset pointer)
into a consuming memory operand, \texttt{ToPackedRTL} checks operand anchors
and def--use coverage so that eliminated rows have no remaining unserved uses.
Conversely, hoisting address expressions aggressively out of loops can hurt
backend code quality by keeping too many derived pointers live simultaneously:
in \texttt{Himeno}'s \texttt{jacobi} stencil, hoisting 28 struct-descriptor
field addresses across the inner loop inflated stack spills, whereas keeping
x86-encodable constant displacements folded at their consuming loads and stores
cut stack-frame references in \texttt{jacobi} from 219 to 152
(\S\ref{sec:eval-rewrites}).  Selection rules must also respect modular
64-bit address wraparound: fusing an aligned low 32-bit load and four high byte
loads into a single 64-bit read is unsound at address $2^{64}-4$, where byte
offsets wrap across $2^{64}$; emitting two 32-bit reads preserves wrapped
accesses while halving the \texttt{SipHash} byte-load sequence from 18
instructions to~9.

\noindent\textbf{Two-stage parallel-copy lowering.}
\ir's block-argument tuples bind destination parameters simultaneously along
each taken CFG edge (\S\ref{sec:star-repr}).  \texttt{ToPackedRTL} lowers each
edge's parallel assignment into sequential virtual-register moves, placing
edge-specific move sequences along split branch arms when outgoing tuples
differ and breaking permutation cycles---such as $(r_2, r_1) \mapsto
(r_1, r_2)$---using a fresh, width-matched snapshot temporary.  A second
parallel-copy problem arises later, when call arguments, builtin operands, and
return values are marshaled between virtual homes and fixed ABI registers or
stack slots whose physical register views or frame intervals may overlap.
Rather than trusting move ordering heuristically, the backend validates the
concrete move sequence against physical locations, operand widths, and
clobbers.

\noindent\textbf{Packed register allocation and capability closure.}
Stock CompCert's register allocator assumes scalar values and scalar stack
slots, an invariant that breaks once 128-bit SIMD vectors coexist with scalar
floating-point code.  On x86-64, a 128-bit \texttt{XMM} register shares
physical storage (\emph{register-view aliasing}) with narrower 32- and 64-bit
scalar floating-point views of the same register; moreover, saving only the low
64-bit scalar view across a function call silently corrupts the upper lanes of
a live 128-bit vector.

\sys's packed allocator runs backward liveness over physical RTL, proposes
register-bank or stack-slot homes, and checks every proposal with a verified
validator covering simultaneous liveness, physical alias units, fixed or
two-address tied operands, scratch reservations, and call clobbers.  A dying
input operand may reuse the result's home, whereas simultaneously live values
may never occupy overlapping alias units.  Any 128-bit vector spilled to memory
or live across a scalar call is assigned a 16-byte-aligned full-width stack
slot so all 128 bits are preserved.

To ensure instruction selection never emits an opcode whose downstream
allocation or ABI plumbing is incomplete, target support is governed by a
verified \emph{transitive capability closure}
(\texttt{Capability\allowbreak Contracts}).  Supporting a packed opcode or
legalized helper call transitively requires matching register-move,
spill/reload, stack-argument, and clobber recipes.  Each capability key lists
its dependencies under a strictly decreasing rank alongside a semantic
realization theorem, checking topological closure before code generation
proceeds.

\noindent\textbf{Whole-unit scalar projection.}
Because most C translation units contain purely scalar code, \sys need not
forgo CompCert's mature post-RTL scalar optimizations and iterated register
coalescing (IRC) allocator (whose proposals in Lean are likewise checked by an
independent validator).  After \texttt{ToPackedRTL}, \sys's
\texttt{Projected\allowbreak Compiler} inspects every instruction of every
internal function---including unreachable blocks---in the translation unit.
When every operation maps cleanly to a scalar CompCert RTL instruction (and
the unit uses neither unprojectable vector/floating-point idioms nor
packed-only concrete \texttt{argc}/\texttt{argv} startup adapters), \sys
projects the entire unit onto CompCert's verified scalar RTL pipeline and
embeds the resulting scalar assembly back into the unified \texttt{PackedAsm}
AST.  If any function uses an unprojectable packed operation, the entire unit
remains on the verified packed allocator and emitter.  The compilation report
(\texttt{compiledBy}) records which emitter produced the artifact, and the
top-level backward-simulation theorem covers both paths
(\S\ref{sec:correctness-thm}).

%-------------------------------------------------------------------------------
\section{Detailed Correctness Proofs and Route Trust Boundaries}
\label{app:correctness}
%-------------------------------------------------------------------------------

Because \sys introduces a pre-selection SSA IR, a 103-visit middle-end
optimizer, and a dual-path SIMD/scalar backend, this appendix details what Lean
proves for a compiled C program, how individual per-stage and per-pass proofs
compose, and where the formal boundary meets unverified toolchain and runtime
components.

\subsection{Request-Level Backward Simulation}
\label{app:correctness-thm}

For native C compilation on System~V Linux x86-64, \sys states its top-level
correctness theorem directly over the pure request dispatcher
\texttt{compileRequest} across all three optimization profiles (\texttt{O0},
\texttt{O1}, and \texttt{O2}; \S\ref{sec:impl-backend}).  Let $q$ be a
well-formed JSON compilation request.  Whenever
$\mathrm{compileRequest}(q) = \mathrm{ok}(o)$, Lean inverts request decoding to
recover the decoded CompCert~C program $P$ (\texttt{Csyntax}), fresh-identifier
supply, target configuration $c$, and chosen assembly syntax tree $A$---such
that encoding $A$ with $q$'s header metadata equals the exact returned payload
$o$---and proves, for every external-call semantics $E$ satisfying the
dynamic-memory helper contract,
{\small\[
  \mathrm{backward\_simulation}
  \bigl(\mathrm{Csem}(E, P),\,\mathrm{PackedAsm}(c, E, A)\bigr).
\]}%
Here \texttt{PackedAsm} denotes \sys's extended x86-64 assembly semantics,
which encompasses both packed SIMD emission and scalar-projected CompCert
assembly (\S\ref{sec:impl-backend}).  Two aspects of this statement directly
prevent integration gaps between the proof and the deployed compiler:

\noindent\textbf{Tying the theorem to the dispatched response.}
Proving correctness only for an internal candidate \ir IR or packed backend
output would leave a soundness loophole if the public dispatcher subsequently
projected the unit onto the scalar emitter or serialized a different artifact.
In \sys's \texttt{O1} branch, the theorem explicitly steps through
\texttt{Projected\allowbreak Compiler} on the selected revision, equates the
returned response $o$ to the encoding of the actually chosen packed or
scalar-projected AST $A$, and matches the \texttt{compiledBy} allocation report.
A companion theorem (\texttt{ReturnsOnly}) proves that enabling effectful
diagnostic stage capture yields the exact same pure compilation output when
successful.

\noindent\textbf{Operational meaning of success and undefined behavior.}
Compilation success ($\mathrm{compileRequest}(q) = \mathrm{ok}(o)$) is an
explicit premise rather than a totality claim over all C inputs: if a unit
exceeds resource budgets, requests an unsupported target recipe, or fails
static validation, \sys refuses cleanly with diagnostics and produces no
assembly witness $A$ (while O1 baseline restoration ensures optional middle-end
passes never turn a compilable baseline program into a refusal;
\S\ref{sec:opt-interface}).  When compilation succeeds, backward simulation
gives the standard CompCert deployment guarantee (\S\ref{sec:overview}):
for every defined execution of $P$, every observable behavior of $A$---exit
status, divergence, and the ordered trace of external I/O and runtime
events---is a permissible behavior of $P$.  If $P$ encounters C undefined
behavior after emitting an observable trace prefix $t$, $A$ must still
reproduce $t$ before any target refinement occurs.

\subsection{Simulation Chain and Key Proof Obligations}
\label{app:correctness-chain}

\sys establishes the top-level backward simulation by composing per-stage
simulations across three major representation boundaries, converting forward
simulations at deterministic internal stages into backward simulations via
target determinacy and source receptiveness~\cite{leroy2009compcert}:

\begin{enumerate}
\item \textbf{Frontend and checked \ir construction (\texttt{Csyntax} $\to$
\texttt{Cminor} $\to$ \ir).}
\sys reuses CompCert4Lean's verified frontend passes from \texttt{Csyntax}
through \texttt{Clight} and \texttt{Csharpminor} to \texttt{Cminor}, then
composes statement flattening, certificate-checked SSA conversion, and bridge
promotion (\S\ref{sec:star-repr}).  The simulation invariant relates
\texttt{Cminor}'s structured statements and call continuations to mutable-CFG
positions and simultaneously relates mutable local environments to block-argument
SSA bindings across active and suspended caller frames.

\item \textbf{Inductive O1 rewrite history (\ir $\to$ \ir).}
Middle-end correctness proceeds by induction over the committed
\texttt{EditHistory} (\S\ref{sec:opt-interface}), composing local row
identities, multi-block CFG restructurings, and interprocedural splices.  Pass
simulations must preserve return continuations for calls already suspended
inside an edited function and supply a well-founded decreasing measure whenever
an edit eliminates silent control steps (such as collapsing an unconditional
latch jump during loop rotation), preventing silent infinite loops from being
masked.

\item \textbf{Selection, allocation, and projection (\ir $\to$
\texttt{PackedAsm}).}
Lowering through \texttt{ToPackedRTL} (\S\ref{sec:impl-backend}) relates SSA
values and parallel block-argument edge tuples to virtual registers and
snapshot-backed move sequences.  On the packed path, checked allocation,
linearization, stacking, and emission relate virtual homes to alias-checked
physical registers and 16-byte-aligned spill slots while mapping logical
inlined activations to disjoint frame intervals under CompCert memory
injections~\cite{leroy2012memory}.  On the projected path, a verified
translation relates scalar physical RTL instructions to stock CompCert RTL,
composes CompCert4Lean's verified post-RTL passes and validated IRC allocator,
and embeds the resulting scalar assembly back into \texttt{PackedAsm}.
\end{enumerate}

\noindent\textbf{Why startup conventions and linking appear in theorem statements.}
A subtle verification pitfall concerns program entry.  Standard \texttt{Csem}
semantics invokes a zero-argument \texttt{main()}.  If a C program instead
declares \texttt{main(int argc, char **argv)} and reads \texttt{argv},
evaluating it under a zero-argument initial state triggers immediate source
failure with an empty trace---rendering backward simulation vacuously true for
any compiled binary.  \sys therefore distinguishes entry domains explicitly
(Table~\ref{tab:route-guarantees}): a separate startup construction builds
admissible initial memory holding NUL-terminated argument strings and a
NULL-terminated \texttt{argv} vector within signed 32-bit bounds, and proves a
dedicated simulation from the selected \ir IR to assembly under that
prepared-argument convention.  Likewise, \texttt{EditHistory} indexes
interprocedural passes by startup mode so closed-world specializations cannot
fire on open library units (\S\ref{sec:opt-interface}), while checked
multi-unit AST linking proves preservation in a normalized global namespace by
transporting symbol-bearing pointers across external event traces
(\S\ref{sec:impl-driver}).

\noindent\textbf{External memory-helper contract.}
Both \texttt{Csem} and \texttt{PackedAsm} share the same external-call model
$E$.  Because bulk or overlapping cell copies and fills in \ir can lower to
runtime helper calls, the request theorem explicitly assumes that $E$
implements prescribed memory and trace transitions for \texttt{memcpy},
\texttt{memmove}, and \texttt{memset} (matched by both symbol name and
signature) in addition to CompCert's standard external-call axioms.  To ensure
these hypotheses are consistent and non-vacuous, the Lean repository
constructs a concrete reference provider satisfying the full contract; showing
that a deployed \texttt{libc} binary realizes $E$ at the machine ABI boundary
remains a standard runtime assumption.

\subsection{Trust Boundaries and Scope}
\label{app:correctness-tcb}

\begin{table}[h]
\centering
\caption{\textbf{Correctness and trust boundaries by route.}
The native C request theorem starts at decoded CompCert C and ends at the
assembly syntax tree returned by the selected emitter.}
\label{tab:route-guarantees}
\smallskip
\small
\setlength{\tabcolsep}{5pt}
\begin{tabularx}{\textwidth}{@{}>{\raggedright\arraybackslash}p{.17\textwidth}
  >{\raggedright\arraybackslash}p{.37\textwidth} >{\raggedright\arraybackslash}X@{}}
\toprule
\textbf{Route} & \textbf{Theorem or evidence} & \textbf{Conditions and trusted components} \\
\midrule
Native C request\newline (O0, O1, O2) &
Lean proves a backward simulation from \texttt{Csem} to the returned
assembly AST, including the choice of packed or scalar-projected code. &
Standard \texttt{Csem} entry, and a
common external-call model satisfying the memory-helper contract.
Source text reaches the theorem through the trusted preprocessor, elaborator
and OCaml--Lean bridge. \\
\addlinespace
Prepared \texttt{argc}/\texttt{argv} &
Startup lemmas construct the argument memory. A separate simulation relates
the chosen \ir IR and its assembly artifact under this entry convention. &
The caller supplies admissible strings, pointers, and initial memory.
Applying this result to a process requires relating OS startup to that state. \\
\addlinespace
Handwritten \ir &
Successful recipe decoding, admission, and lowering give behavior theorems
from the admitted \ir IR to its target artifact. &
The recipe must satisfy its target's capability and entry contracts.
Addressed execution needs a placement relation. The Apple mixed route also
requires target-specific numerical certificates. \\
\addlinespace
Fixed LLVM module &
Conversion digests, local legalization lemmas, and execution oracles support
the fixed-module backend comparison. &
Whole-module preservation across LLVM flags, undefined values, ABI adapters,
and runtime calls remains open. \\
\addlinespace
Linked executable &
Link-map and symbol checks validate executable bindings. ABI fixtures and
workload oracles exercise the resulting binaries. &
Execution relies on the Lean compiler/runtime, assembly printer, host
assembler and linker, libc and other external code, and hardware. \\
\bottomrule
\end{tabularx}
\par\smallskip
\begin{minipage}{\textwidth}\small
CI audits the native request theorem and its dependencies in the Lean kernel.
Its axiom set is \texttt{propext}, \texttt{Classical.choice}, and \texttt{Quot.sound}.
\end{minipage}
\end{table}

Table~\ref{tab:route-guarantees} summarizes the formal guarantee or empirical
evidence associated with each compilation route used in this paper.

\noindent\textbf{Kernel audit and Trusted Computing Base (TCB).}
Continuous integration elaborates \sys's public request-theorem roots with
warnings treated as errors and recursively audits their transitive dependencies
in the Lean~4 kernel (\S\ref{sec:eval-cost-gen}).  Across the entire native
proof chain, the theorem depends solely on Lean's three standard foundational
axioms---\texttt{propext} (propositional extensionality),
\texttt{Classical.\allowbreak choice}, and \texttt{Quot.sound}---with zero
\texttt{sorry} placeholders or custom compiler axioms.

Outside the Lean proof, deploying a compiled executable trusts: (1)~the Lean~4
kernel, compiler, and native runtime executing \texttt{compileRequest};
(2)~the pinned OCaml CompCert~3.17 C preprocessor and elaborator, the Python
driver wrapper, and the typed JSON interchange decoding source text into
\texttt{Csyntax} (\S\ref{sec:impl-driver}); and (3)~CompCert's assembly
expansion and printer, the host assembler and system linker (including
operational linker-map and ELF symbol checks for direct-executable bindings),
\texttt{libc} and external libraries, OS process startup, and the underlying
processor.  Offline AI coding agents and reference LLVM traces sit strictly
outside the TCB: an unsound agent edit either fails Lean kernel checking during
development or is never committed to the compiler.

\noindent\textbf{Handwritten \ir and experimental LLVM importer boundaries.}
Two auxiliary routes support backend and cross-architecture evaluation
(\S\ref{sec:eval}) under distinct trust boundaries.  Handwritten \ir modules
bypass C elaboration and enter at recipe admission, yielding verified
\ir-to-assembly behavior theorems conditioned on target capability closure,
placement histories when pointers are observed numerically, and target-specific
floating-point certificates on the mixed scalar/NEON Apple Silicon route.

By contrast, the LLVM-to-\ir converter used in route~\texttt{I} of our four-way
evaluation (\S\ref{sec:eval-setup}) is an \emph{unverified experimental
instrument} designed solely to feed identical LLVM-optimized computations into
\sys's backend and \texttt{llc}.  Although the converter enforces deterministic
IR digests, complete entity and instruction accounting, isolated
legalization lemmas, and passes all 221 workload execution oracles, whole-module
semantic preservation from arbitrary LLVM IR remains open---including coherent
\texttt{freeze} choices across loops, x87 80-bit extended-precision semantics,
aggregate padding and pointer-fragment copies, System~V variadic overflow ABIs,
and \texttt{setjmp} environments.  This converter is never invoked when
compiling C programs with \sys.

\fi

%%%%%%%%%%%%%%%%%%%%%%%%%%%%%%%%%%%%%%%%%%%%%%%%%%%%%%%%%%%%%%%%%%%%%%%%%%%%%%%%
\end{document}